\documentclass[11pt]{article}
\usepackage[margin=1.08in]{geometry}
\usepackage[T1]{fontenc}
\usepackage{lmodern,microtype,amsmath,amssymb,amsthm,mathtools,booktabs,array}
\usepackage[hidelinks]{hyperref}
\usepackage[capitalise,noabbrev]{cleveref}
\allowdisplaybreaks[2]
\newtheorem{theorem}{Theorem}[section]
\newtheorem{lemma}[theorem]{Lemma}
\newtheorem{corollary}[theorem]{Corollary}

\theoremstyle{definition}

\newcommand{\OPT}{\operatorname{OPT}}
\newcommand{\supp}{\operatorname{supp}}
\newcommand{\poly}{\operatorname{poly}}

\newcommand{\Z}{\mathbb{Z}}
\newcommand{\N}{\mathbb{N}}
\title{The Approximation Complexity of Minimum-Entropy and Concave-Cost Couplings}
\author{Haoran Wang\\\texttt{whr.hrwang@gmail.com}}
\date{}
\begin{document}
\maketitle
\begin{abstract}
Minimum-entropy coupling seeks a joint distribution of least entropy with prescribed marginals. Previous approximation schemes for Shannon entropy treated a fixed number of marginals. We give a deterministic additive EPTAS for arbitrarily many marginals and every finite positive rational R\'enyi order. For fixed order $\alpha$, the running time is $2^{\widetilde O_\alpha(\varepsilon^{-1-1/\min\{\alpha,1\}})}L^{O(1)}$, where $L$ is the input length. Under ETH, the precision exponent cannot be smaller than $1/\min\{\alpha,1\}$, even for two marginals. Our algorithm combines common deletion, binary refinement, and local configuration rounding. For separable concave costs, we give a multiplicative EPTAS under effective inverse-scale bounds and constant-factor hardness for wide accessible cost plateaus. For costs proportional to $\exp(-(2+\ln(1/x))^\beta)$ with rational $0<\beta<1$, this yields an EPTAS above $\beta=1/2$ and constant-factor hardness at or below it. Under $\mathrm P\ne\mathrm{NP}$, we show that effectiveness cannot be omitted even for sublinear inverse-scale increments, and that fixed-accuracy approximation can have intermediate complexity.
\end{abstract}

\section{Introduction}
Given discrete distributions $p_1,\ldots,p_m$, a coupling is a joint distribution with these marginals. The minimum-entropy coupling problem asks for a coupling of smallest entropy. Equivalently, it seeks a random seed of minimum entropy from which every marginal can be generated by a deterministic map. This formulation arises in entropic causal inference, functional representation, and the estimation of information from marginals \cite{KDVH17a,KSS15,CGV19}. Minimum-entropy couplings also characterize maximally efficient procedures in an information-theoretic model of perfectly secure steganography \cite{DSKFS23}. The problem is strongly NP-hard even for two marginals \cite{KSS15}. We study how its approximation complexity depends on the number of marginals, the required accuracy, and the choice of entropy or concave cost.

\subsection{Motivation}
The number of possible joint outcomes grows as the product of the marginal support sizes. Instead of enumerating these outcomes, we view a coupling as a common multiset of probability atoms. Each marginal is obtained by packing these atoms into bins of prescribed capacities. The central difficulty is that the same atom multiplicities must be feasible in every marginal, although the placements can differ. Rounding the packings separately may therefore destroy the existence of a common source. As the number of marginals grows, the cost of restoring agreement must remain small.

Several works have established constant additive approximations for Shannon entropy. Cicalese, Gargano and Vaccaro obtained a one-bit guarantee for two marginals \cite{CGV19}. Rossi proved the one-bit guarantee for the greedy algorithm with two marginals \cite{R19}. For an arbitrary number of marginals, Li obtained a two-bit guarantee \cite{Li21}, which Compton improved to $\log_2 e\approx1.44$ bits for the greedy algorithm \cite{C22}. The profile method of Compton et al. gives guarantees of approximately $0.53$ bits for two marginals and $1.22$ bits for an arbitrary number of marginals \cite{CKQGK23}. More recently, Compton obtained a polynomial-time approximation scheme for a fixed number of marginals. Its running time is $n^{\poly(1/\varepsilon)\exp(O(m))}$ when the marginal supports have size at most $n$ \cite{C26}. This leaves open whether an arbitrarily small additive error is possible in polynomial time when the number of marginals is part of the input. We ask for a stronger running time: a polynomial in the full input length whose exponent is independent of the requested accuracy. We also ask how close such a scheme can come to the optimal dependence on the accuracy.

A second question concerns the role of the entropy itself. For a probability vector $q$, define the R\'enyi entropy by
\[
 H_\alpha(q)=\frac{1}{1-\alpha}\log_2\left(\sum_jq_j^\alpha\right)\quad(0<\alpha<\infty,\ \alpha\ne1),\qquad H_1(q)=-\sum_jq_j\log_2q_j.
\]
Prior work gives additive approximation guarantees for particular algorithms for R\'enyi coupling \cite{MWW25,YS25,YS26}. Min-entropy can be minimized exactly \cite{YS25,YS26}. At order zero, minimizing entropy is equivalent to minimizing the number of nonzero joint probabilities. For two marginals this is pure fixed-charge transportation with uniform costs, which is APX-hard under $\mathrm{NP}\ne\mathrm{BPP}$ \cite{LLCX26}. Our numerical packing gap also gives deterministic constant-gap hardness at order zero, even when one marginal is uniform (\cref{cor:zero-order}). These different behaviors raise two questions: whether approximation schemes exist at every finite positive rational order, and how their running times depend on $\alpha$. An additional difficulty is that an additive error in R\'enyi entropy corresponds to a relative error in the power sum, with the direction of optimization changing at order one.

More generally, one can assign a cost $f(x)$ to an atom of mass $x$ and minimize the sum of these costs \cite{CKQGK23}. Concavity makes splitting atoms costly: for example, splitting an atom of mass $w$ into two positive pieces increases the cost by $f(w-u)+f(u)-f(w)$. A numerical packing constraint may force many such splits, even when the pieces that have to be moved are very small. Whether the resulting loss is significant depends on the decay of $f$ across probability scales. The same behavior governs approximation algorithms: their rounding errors depend on how rapidly the costs of small fragments decay. This suggests measuring the local growth of inverse cost scales, which describe the probability range needed to decrease the cost by a given factor. We ask when this growth permits a multiplicative approximation scheme, when it allows a numerical packing reduction to create a constant gap, and whether asymptotic bounds alone suffice for a uniform algorithm.

\subsection{Main results}
Throughout the paper, $L$ is the total binary encoding length of the data supplied to the algorithm. It includes the explicit rational marginals and, when supplied as inputs, the rational accuracy $\varepsilon$, the rational R\'enyi order $\alpha$, and any rational decision threshold. A fixed cost function $f$ is not part of the input. An approximation scheme achieves additive error $\varepsilon$ for entropy or a factor $1+\varepsilon$ for concave costs, as specified in each result. An efficient polynomial-time approximation scheme (EPTAS) is a single algorithm with running time $F(1/\varepsilon)L^{O(1)}$ for a computable function $F$. Its polynomial exponent is independent of both the accuracy and the number of marginals. We use effective PTAS for a more general uniform scheme whose running time at accuracy $\varepsilon=2^{-j}$ is bounded by $F(j)(L+1)^{d_{\mathrm{time}}(j)}$ for computable integer-valued functions $F,d_{\mathrm{time}}$. Unlike an EPTAS, an effective PTAS may have a polynomial exponent that grows with the accuracy index. Both require a single algorithm and a computable time bound, whereas the existence of a polynomial-time algorithm for each fixed accuracy does not require such uniformity. For the parameter-dependent bounds it suffices to consider dyadic accuracies, since a rational accuracy can be rounded down to a dyadic one within a factor of two.

\paragraph{Entropy and precision.} Our first result resolves the unrestricted-marginal approximation question with an additive EPTAS for every finite positive rational R\'enyi order.

\begin{theorem}\label{thm:renyi}
For every fixed interval $[\alpha_0,\alpha_1]\subset(0,\infty)$, there is a deterministic algorithm which, given rational $\alpha\in[\alpha_0,\alpha_1]$ and $\varepsilon\in(0,1)$, returns an exact coupling $Q$ satisfying
\[
 H_\alpha(Q)\le \min_{Q'} H_\alpha(Q')+\varepsilon.
\]
Its running time is $F_{\alpha_0,\alpha_1}(1/\varepsilon)L^{O(1)}$. For fixed $\alpha$ the running time can be taken to be
\[
\begin{cases}
2^{\widetilde O_\alpha(\varepsilon^{-1-1/\alpha})} L^{O(1)}, & 0<\alpha<1,\\
2^{\widetilde O(\varepsilon^{-2})} L^{O(1)}, & \alpha=1,\\
2^{\widetilde O_\alpha(\varepsilon^{-2})} L^{O(1)}, & 1<\alpha<\infty.
\end{cases}
\]
\end{theorem}

For Shannon entropy and all fixed orders greater than one, the precision exponent is at most two, up to logarithmic factors. The following lower bound shows that the required dependence on precision changes with the entropy order.

\begin{theorem}\label{thm:eth}
Assume the exponential time hypothesis (ETH) \cite{IPZ01}. For every fixed positive rational $\alpha$ and every $0<\delta<1/\min\{\alpha,1\}$, there is no additive $\varepsilon$-approximation algorithm for minimum R\'enyi entropy coupling with running time
\[
 2^{O((1/\varepsilon)^{1/\min\{\alpha,1\}-\delta})} L^{O(1)}.
\]
This holds for two marginals, one of which is uniform.
\end{theorem}

The table summarizes the approximation results over the full entropy spectrum. Entries for finite positive orders are precision exponents; the endpoint entries use the indicated qualitative guarantees. The lower exponent $d$ means that ETH excludes a running time $2^{O(\varepsilon^{-(d-\delta)})}L^{O(1)}$ for every fixed $\delta\in(0,d)$.
\begin{center}
\begin{tabular}{@{}lcc@{}}
\toprule
R\'enyi order & Upper bound (arbitrary $m$) & Lower bound (two marginals)\\
\midrule
$\alpha=0$ & --- & Constant-gap NP-hard\\
$0<\alpha<1$ & $1+1/\alpha$ & $1/\alpha$\\
$1\le\alpha<\infty$ & $2$ & $1$\\
$\alpha=\infty$ & Exact polynomial time & ---\\
\bottomrule
\end{tabular}
\end{center}
For every fixed positive rational order the two exponents differ by one, and their ratio tends to one as $\alpha\downarrow0$.

\paragraph{Concave costs and scale transitions.} Let $f:[0,1]\to[0,1]$ be continuous, nondecreasing and concave, with $f(0)=0$ and $f(1)=1$. We minimize $C_f(Q)=\sum_z f(Q(z))$ and seek a multiplicative approximation. Define the inverse cost scales and their local growth parameter by
\begin{equation}\label{eq:lambda}
 s_k=\inf\{s\ge 0:f(2^{-s})\le 2^{-k}\},\qquad
 \Lambda_f=\sup_{h\in\N,\ h\ge1}\limsup_{k\to\infty}\frac{s_{k+h}-s_k}{k}.
\end{equation}
The difference $s_{k+h}-s_k$ measures the logarithmic range of probabilities over which the cost falls by a factor of $2^h$. We consider fixed window lengths $h$, allowing the scale increments to vary irregularly with $k$.

A fixed function $f$ is polynomial-time evaluable if its value at a rational input can be approximated to absolute error $2^{-t}$ in time polynomial in the input length and $t$. We call an inverse-scale bound effective if its additive constants for fixed window lengths can be bounded by a computable function of the window length.

\begin{theorem}\label{thm:concave}
Let $f$ be a fixed polynomial-time evaluable concave cost as above. If $\Lambda_f<1$, then for every fixed $\varepsilon>0$ there is a deterministic polynomial-time $(1+\varepsilon)$-approximation algorithm for minimum $f$-cost coupling with an arbitrary number of marginals. The polynomial exponent can be chosen independently of $\varepsilon$. Moreover, if there are a rational $\lambda<1$ and effective constants $C_h$ such that
\begin{equation}\label{eq:subcritical}
 s_{k+h}-s_k\le \lambda k+C_h\qquad(k,h\ge1),
\end{equation}
then the problem admits a deterministic multiplicative EPTAS. The EPTAS conclusion also holds if, for some $\gamma>4$, the following effective bounds hold for every fixed $h\ge1$:
\begin{equation}\label{eq:critical}
 s_{k+h}-s_k\le k-\gamma\log_2(k+2)+C_h\qquad(k\ge1).
\end{equation}
\end{theorem}

For $\Lambda_f<1$, every rational $\lambda$ strictly between $\Lambda_f$ and $1$ gives finite constants $C_h$ in \eqref{eq:subcritical}. Condition \eqref{eq:critical} covers some costs at $\Lambda_f=1$. In the opposite direction, numerical packing constraints yield constant-gap hardness when sufficiently wide cost plateaus occur at accessible scales. The precise condition is given in \cref{thm:plateau}. These results give a sharp transition for the following family.

\begin{theorem}\label{thm:phase}
Fix a rational $\beta\in(0,1)$ and define $f_\beta(0)=0$ and, for $x>0$,
\[
 f_\beta(x)=\exp\bigl(2^\beta-(2+\ln(1/x))^\beta\bigr).
\]
If $\beta>1/2$, minimum $f_\beta$-cost coupling has a deterministic multiplicative EPTAS. If $\beta\le 1/2$, there is a constant $\eta_\beta>0$ such that a multiplicative $(1+\eta_\beta)$-approximation is NP-hard, even for two marginals.
\end{theorem}

At the critical inverse-scale value $\Lambda_f=1$, we give two explicit costs with different approximation complexities: one admits an EPTAS, while the other is hard to approximate within a fixed factor under ETH (\cref{thm:critical-pair}).

\paragraph{Uniformity and intermediate complexity.} The positive scale theorem separates two assertions: fixed-accuracy tractability under $\Lambda_f<1$ and a uniform EPTAS under effective bounds. Are these bounds an additional computational restriction, or can the asymptotic scale condition alone guarantee a uniform scheme? The next theorem shows that effectiveness cannot be omitted in general. Even at $\Lambda_f=0$, and even for a strictly concave cost that is exactly evaluable in polynomial time, fixed-accuracy tractability need not extend to an effective PTAS.

\begin{theorem}\label{thm:uniformity}
Assume $\mathrm P\ne\mathrm{NP}$. There exists a fixed continuous, strictly increasing, strictly concave cost $f$ with $f(0)=0$, $f(1)=1$, which is exactly evaluable in polynomial time at rational inputs and has $\Lambda_f=0$. For every fixed accuracy $\varepsilon>0$, minimum $f$-cost coupling has a deterministic polynomial-time $(1+\varepsilon)$-approximation algorithm for an arbitrary number of marginals. Yet the problem has no deterministic effective PTAS, even for two marginals.
\end{theorem}

The preceding results also raise a question about the scope of a complexity classification. The scale conditions give EPTASs for some costs and constant-factor hardness for others, but must every fixed cost without a PTAS have an NP-hard gap at some constant accuracy? Our final theorem shows that this need not hold. For a rational $\eta>0$, the promise problem $\operatorname{Gap}_f(\eta)$ takes a marginal instance and a rational threshold $T>0$ and asks to distinguish $\OPT_f\le T$ from $\OPT_f\ge(1+\eta)T$.

\begin{theorem}\label{thm:ladner}
Assume $\mathrm P\ne\mathrm{NP}$. There exists a fixed continuous, strictly increasing, strictly concave cost $f$ with $f(0)=0$, $f(1)=1$, such that $f$ is exactly evaluable in polynomial time at rational inputs and the following hold:
\begin{enumerate}
\item Minimum $f$-cost coupling has no deterministic PTAS.
\item For every fixed rational $\eta>0$, $\operatorname{Gap}_f(\eta)$ is not NP-hard under deterministic polynomial-time many-one reductions to the promise problem.
\end{enumerate}
\end{theorem}

\subsection{Main ideas}
\paragraph{Synchronizing marginal packings.} Rounding a packing in one marginal may remove atoms that are retained in another. Taking the union of these losses can make the error grow with the number of marginals. We instead use the fact that a missing atom can occupy the former position of any larger atom. If $\mathcal M_i$ is the multiset missing from marginal $i$, the count function
\[
 \max_i |\{w\in\mathcal M_i:w\ge t\}|
\]
defines a single common deletion multiset. By matching missing atoms to larger deleted ones, every marginal can pack all the surviving atoms. We can then complete the same partial source in all marginals, with the repair controlled by a common bound on the residual capacities.

\paragraph{Choosing and compressing the head.} The algorithm enumerates large-atom multiplicities and recovers one legal placement in each marginal, then solves a configuration LP for the smaller atoms. Fixing an arbitrary placement can be expensive if too many atoms lie above the threshold. Let $R(a)$ count the atoms of a comparison source larger than $a$. Changing their placement affects at most $2R(a)$ bins in each marginal; for R\'enyi order $\alpha$ the repair costs $O(a^\alpha R(a))$ in a shifted power objective. For any source $q$ with weights at most $b$,
\[
 \sum_{j\ge0}(2^{-j}b)^\alpha R(2^{-j}b)\le\frac{1}{1-2^{-\alpha}}\sum_{w\in q}w^\alpha.
\]
A short range of thresholds must therefore contain one with a sufficiently small repair cost.

Enumerating exact head counts can still be expensive. Rounding counts down and splitting all excess atoms directly to the tail is particularly costly below order one. Instead, we organize the grid into chains $w,w/2,w/4,\ldots$ and replace each excess atom by two atoms of the next type. Prefix masses characterize which count vectors can be obtained by such refinements, and their minimum across marginals gives a common comparison vector. Let $m_j$ be the original mass at chain level $j$ and let $\Delta_j$ be the mass split from that level to the next. The final count vector satisfies
\[
 \Delta_j\le\sigma(m_j+\Delta_{j-1}),\qquad \sigma=O(\varepsilon).
\]
The cost of splitting at level $j$ is proportional to $w_j^{\alpha-1}$ per unit mass. The recurrence gives a geometric convolution, which bounds the total cost increase by $O(\varepsilon)$ times the original power sum. This allows us to round head counts at a precision that does not shrink exponentially with the depth of the head.

\paragraph{Local configurations and cost-adapted grids.} The tail contains many types of very different sizes. A single rounding bound proportional to their total number can be too large, while a capacity-indexed configuration network may have a large numerical state space. We group bins by capacity scale, represent the larger atoms through local configurations, and assign the smaller atoms to shared pools. For dyadic weights with different grid units, a carry network represents integer configurations in size polynomial in the number of types, their mantissas, and their bit lengths. Joint slot rounding across the groups provides a common bound on the missing atoms.

The repair cost for a concave objective is controlled by $I_f(v)=\int_0^v f(t)\,dt/t$ through the truncated residual capacities. For R\'enyi entropy a shifted power objective has a continuous limit at order one. Above one, we also need to bound the power loss relative to the comparison source. We pack pool atoms in decreasing order: if an atom of weight $v$ cannot fit, every bin in its group already contains substantial mass made up of atoms of weight at least $v$. Integrating the resulting count bound controls the relative power loss. For a general concave cost, the inverse-scale hypothesis gives $I_f(2^{-s_k})=O_f((k+1)2^{-k})$, while a fixed-cost-factor refinement in layer $k$ needs at most $O_f(2^{\lambda k+C_h})$ types for a window of length $h$. Using these two bounds together, the local rounding errors are bounded by a polynomial factor times $2^{-(1-\lambda)k}$, which is summable when $\lambda<1$.

\paragraph{Numerical gaps and the critical scale.} To obtain hardness, numerical packing constraints must force splits whose total cost is large relative to the comparison objective. A target column containing only intact source atoms corresponds to an exact packing bin. In a NO instance, a constant fraction of the bins must involve splits. At probability scale $w$, the smallest positive split has mass $w/B$, where $B$ is the integer target capacity. For slowly decaying costs, the loss is bounded below by a constant times $M f(w/B)$ on an appropriate cost plateau, whereas the comparison cost is at most $1+O(M f(w))$. Here $M$ is the number of bins. Choosing $M$ comparable to $1/f(w)$ makes this loss significant. To bring the required logarithmic probability span close to $\log_2 M$, we pad the numerical instance with copies isolated by Behrend-type labels. The inverse-scale threshold compares this span with the width over which the cost changes by a fixed factor. For the R\'enyi precision lower bounds, we use an independent count and subtype encoding to recover local packing constraints and lower-bound the number of split atoms.

\paragraph{Finite prefixes and computability.} Polynomial-time evaluation of a cost at a rational point does not supply a computable bound on when its asymptotic scale behavior begins. To separate these properties, we use the fact that every finite rational instance depends only on a finite range of probability scales. Its positive transportation vertex coordinates have an input-dependent rational lower bound. Once the cost is fixed above this bound, the optimum remains unchanged under extensions closer to zero. Delayed diagonalization places hard regions at progressively smaller probabilities, preserving a counterexample to each candidate algorithm. For the uniformity theorem, their relative widths tend to zero while the associated hard accuracies also tend to zero. For intermediate complexity, we alternate easy and hard extensions to defeat both fixed-accuracy algorithms and proposed reductions.

\section{Common sources and rounding}\label{sec:tools}
We omit zero marginal entries. Write $N=\sum_i|\supp p_i|$. A multiset $S$ of nonnegative weights is a common source if, for every $i$, its weights can be partitioned into bins with capacities $p_{ij}$, with equality in each bin. A partial source requires only that the assigned mass not exceed capacity. Recording the bin of each weight for every marginal gives joint outcomes. We can merge equal joint outcomes, because $f(x)+f(y)\ge f(x+y)$ for a concave function with $f(0)=0$ and $x+y\le1$. The same inequality holds for the Shannon cost and for $-x^\alpha$ when $\alpha>1$. Thus common sources and couplings have the same optimum for the objectives studied here. We use subdistributions of total mass at most one, with equal total mass in all marginals, to represent residual capacities.

For each of these objectives an optimum exists at a vertex of the transportation polytope: the separable objective to minimize is concave, and the polytope is compact. Its constraint matrix has rank at most $N$. Hence there is an optimal coupling with at most $N$ nonzero entries. In the case of two marginals with entries in $D^{-1}\Z$, every vertex lies in $D^{-1}\Z$ by total unimodularity of the bipartite incidence matrix.

\subsection{Greedy completion and a common deletion rule}
For residual capacities $r_{ij}$ of equal total mass, the greedy algorithm selects a largest remaining bin in every marginal, takes the minimum $w$ of these maxima, and subtracts $w$ from all selected bins \cite{KDVH17b}. It outputs a source of at most $N$ weights. The weights are nonincreasing. If we cap each step by $a$, then a step which does not empty a bin contributes mass $a$, so the number of steps is at most $N+\lceil r/a\rceil$, where $r$ is the total residual mass.

\begin{lemma}\label{lem:greedy}
Let $G$ be the uncapped greedy source for residual capacities $r_{ij}$. Then for every $t>0$,
\[
 \sum_{w\in G:\,w\le t}w\le \max_i\sum_j\min(r_{ij},t).
\]
If the right-hand side is at most $\sum_l\min(v_l,t)$ for a common multiset of upper bounds $v_l$, then
\begin{equation}\label{eq:integral}
 C_f(G)\le \sum_l I_f(v_l),\qquad I_f(v)=\int_0^v\frac{f(t)}{t}\,dt.
\end{equation}
For a concave nonnegative cost on $[0,a]$ with $f(0)=f(a)=0$, the envelope conclusion also holds for greedy capped at $a$, replacing every $v_l$ by $\min(v_l,a)$. If every marginal has at most $n_*$ nonzero residual bins, the total mass is $r\le n_*a$, and the greedy algorithm is capped by $a$, its $f$-cost is at most $n_* I_f(r/n_*)$.
\end{lemma}
\begin{proof}
At the first step of the uncapped greedy algorithm whose weight is at most $t$, all remaining capacities of some marginal are at most $t$. They are also no larger than their initial values $r_{ij}$. The mass remaining at that step is the left-hand side. This proves the first inequality.

The cost per unit mass $\chi(t)=f(t)/t$ is nonincreasing by concavity. For any finite source $G$ of total mass $r$, integration with respect to the nonnegative measure $-d\chi(t)$ gives
\[
 C_f(G)=r \chi(1)+\int_{(0,1]}\sum_{w\in G:\,w\le t}w\,(-d\chi(t)).
\]
For a single upper bound $v$, integration by parts (or Tonelli's theorem) gives
\[
 v \chi(1)+\int_{(0,1]}\min(v,t)(-d\chi(t))=\int_0^v \chi(t)\,dt.
\]
Taking $t=1$ in the common envelope gives $r\le\sum_l v_l$. Since $\chi(1)\ge0$, the first conclusion follows. The integral may be infinite, in which case the bound remains valid.

For greedy capped at $a$, the first inequality holds for every $t<a$ because a step below the cap must be determined by a marginal maximum. On $[0,a]$ the same Stieltjes identity has boundary term $r f(a)/a=0$. For any envelope term, Tonelli's theorem gives $\int_{(0,a)}\min(v_l,t)(-d\chi(t))=\int_0^{\min(v_l,a)}\chi(t)\,dt$. This proves the capped envelope assertion.

For the capped algorithm, let $s$ be the mass before a step. Each marginal has a bin of size at least $s/n_*$. Since $s/n_*\le a$, the selected weight $w$ satisfies $w\ge s/n_*$. Therefore
\[
 f(w)\le w \chi(s/n_*)\le\int_{s-w}^s \chi(t/n_*)\,dt.
\]
Summing over the steps gives $n_* I_f(r/n_*)$. This argument also applies to a concave cost defined only on $[0,a]$, provided its ratio to $t$ is nonincreasing there.
\end{proof}

\begin{lemma}\label{lem:delete}
Let $S$ be a finite multiset of positive weights. Suppose marginal $i$ has a packing of $S\setminus \mathcal M_i$, where $\mathcal M_i\subseteq S$. There is a common deletion $\mathcal D\subseteq S$ with
\begin{equation}\label{eq:delete}
 |\{w\in \mathcal D:w\ge t\}|=\max_i|\{w\in \mathcal M_i:w\ge t\}|\qquad(t>0).
\end{equation}
Every marginal can pack $S\setminus \mathcal D$. The increase in its truncated residual capacity $\sum_j\min(r_{ij},t)$ is at most $\sum_{w\in \mathcal D}\min(w,t)$. If the right-hand side of \eqref{eq:delete} is bounded by $\sum_l\mathbf1_{\{v_l\ge t\}}$, then $\sum_{w\in \mathcal D}\varphi(w)\le\sum_l \varphi(v_l)$ for every nonnegative nondecreasing $\varphi$ with $\varphi(0)=0$.
\end{lemma}
\begin{proof}
As $t$ decreases through each distinct weight $v$ of $S$, the maximum in \eqref{eq:delete} increases by an integer between zero and the multiplicity of $v$ in $S$. Choose that many copies of $v$ for $\mathcal D$. For each marginal, subtract the common occurrences in $\mathcal D\cap \mathcal M_i$ from both sides of the domination inequalities. They imply
\[
 |(\mathcal M_i\setminus \mathcal D)\cap[t,1]|\le |(\mathcal D\setminus \mathcal M_i)\cap[t,1]|\qquad(t>0).
\]
Consequently the missing weights in $\mathcal M_i\setminus \mathcal D$, sorted in decreasing order, inject into weights in $\mathcal D\setminus \mathcal M_i$ which are at least as large. Replace each matched larger weight in its bin by the corresponding missing weight and delete the remaining members of $\mathcal D\setminus \mathcal M_i$. Each such operation releases at most the mass of the deleted larger weight in that bin. Subadditivity of $x\mapsto\min(x,t)$ gives the stated envelope. Finally, the sorted elements of $\mathcal D$ are bounded coordinatewise by the sorted $v_l$, padded by zeros. This proves the last assertion.
\end{proof}

We will also use the following elementary packing fact. If weights of total mass at most the total bin capacity are packed in nondecreasing order by next-fit, the number of unplaced weights is at most the number $n_*$ of bins. Indeed, if the smallest unplaced weight is $v$, each unused bin capacity is less than $v$. Thus the total unplaced mass is less than $n_*v$; every unplaced weight is at least $v$. If all weights are at most $a$, the mass of the unplaced weights is at most $n_*a$.

\begin{lemma}\label{lem:prefix}
Suppose a complete source $S$ contains $R$ weights larger than $a$. Fix any legal placement of precisely these larger weights in each marginal. The remaining weights can be changed to give a complete common source with all new weights at most $a$, using a common deletion of at most $2R$ small weights and a repair of mass at most $2Ra$ with at most $4R$ residual bins per marginal. For a concave cost $f$ the increase is at most $4R I_f(a)$.
\end{lemma}
\begin{proof}
In marginal $i$, the bins containing a large weight before or after the change form a set of at most $2R$ bins. Their total residual capacity is unchanged, and outside this set the old small weights remain in their bins. Apply next-fit in nondecreasing order to the old small weights in the affected bins. At most $2R$ weights are unplaced. Apply \cref{lem:delete} to these unplaced multisets. The common deletion contains at most $2R$ weights, all at most $a$, and the additional residual bins outside the affected set are among the positions of deleted weights. There are thus at most $4R$ nonzero residual bins. Capped greedy completion and \cref{lem:greedy} give the bound. The repair has at most $N+2R$ weights. When $R=0$, no change is necessary.
\end{proof}

\begin{lemma}\label{lem:threshold-average}
Let $x_j\ge0$ and $y_j>0$ be two sequences, with $\sum_j x_j\le V$. If a finite index set $J$ satisfies $\sum_{j\in J}y_j^{-1}>1/\eta$, then some $j\in J$ satisfies $y_jx_j\le\eta V$.
\end{lemma}
\begin{proof}
If $V=0$ the conclusion holds at every index. Otherwise, if $y_jx_j>\eta V$ for each $j\in J$, summing gives
\[
 \sum_j x_j\ge\sum_{j\in J}x_j>\eta V\sum_{j\in J}y_j^{-1}>V,
\]
which contradicts the hypothesis.
\end{proof}

\subsection{Configuration polytopes}\label{sec:configs}
For a finite list of dyadic weights $w_1,\ldots,w_d$, the configurations for a bin of capacity $p$ are integer count vectors $z\ge0$ with $\sum_jw_jz_j\le p$. In our grids each weight can be expressed as $w_j=m_j2^{-e_j}$ for a positive integer $m_j\le U$. Their exponents need not be close.

\begin{lemma}\label{lem:carry}
The convex hull of these configurations has an extended linear formulation of size polynomial in $d,U$ and the maximum bit length of the weights and capacity. It can be constructed in that time.
\end{lemma}
\begin{proof}
Multiply by a common dyadic denominator $2^{e_*}$. The configuration inequality becomes
\[
 \sum_{j=1}^d m_j2^{r_j}z_j\le \widehat p,\qquad \widehat p=\lfloor2^{e_*} p\rfloor,\quad r_j=e_*-e_j\ge0.
\]
Add a nonnegative integer slack to obtain equality. If $\widehat p=0$, the only configuration is zero. Otherwise, use $d_b=\lceil\log_2(\widehat p+1)\rceil$ binary digits for each count and the slack. All feasible counts and the slack fit in these digits. At binary position $l$, process in turn the digits of the variables whose shifted position is $l$. Choosing a digit zero or one adds zero or $m_j$ to the current integer sum. The slack adds zero or one. Starting with incoming carry $c_l$, enforce
\[
 c_l+\sum_{j:\,0\le l-r_j<d_b}m_j z_{j,l-r_j}+d_l=\widehat p_l+2c_{l+1},
\]
where $\widehat p_l$ is the $l$-th digit of $\widehat p$, $d_l$ the slack digit (or zero outside its range), $c_0=0$, and the final carry is zero. If $c_l\le dU+1$, then $c_{l+1}\le dU+1$. While processing the digits the partial sum is at most $2(dU+1)$. The process is a directed acyclic graph with polynomially many positions, digit substeps and integer states. Each path from the initial to the terminal state represents exactly one feasible choice of count and slack digits. Give an edge choosing digit $z_{j,h}=1$ the vector label $2^h \mathbf e_j$, with $\mathbf e_j$ the $j$-th unit coordinate vector. The total label of a path is its configuration. The unit-flow polytope is the convex hull of path flows, so projection by these labels gives the required formulation. All labels have polynomial bit length.
\end{proof}

In a configuration LP, each bin is assigned a convex combination of configurations. We require the total count vector in each marginal to equal a common nonnegative real vector $x$. For a fixed $x$ the product of bin configuration polytopes can be intersected with the $d$ count equalities. Decompose any feasible flow into polynomially many paths and then take a basic feasible solution on these columns. With $n_*$ bins there are at most $n_*+d$ positive coefficients, since each bin contributes one normalization equation. Every bin has at least one positive coefficient. Hence at most $d$ bins use more than one configuration. The same argument applies within any group of bins with its own fixed local count vector.

\subsection{Local configurations and joint rounding}\label{sec:local-round}
Fix a finite dyadic grid $\mathcal W\subseteq(0,a]$ and group the positive residual capacities in each marginal into groups indexed by $k$. In group $k$, let $u_k$ be a fluid cutoff, $z_k$ an upper bound on eligible weights, $P_k$ the number of eligible types larger than $u_k$, and $n_k$ the maximum number of bins in that group over the marginals. We allow empty groups. For a bin of capacity $p$ in group $k$, use the configuration polytope for types $u_k<w\le p$ (restricted to $\mathcal W$). Types $w\le u_k$ are placed fractionally in a pool for the group. The capacity of the pool is the sum of its bin capacities minus their total expected configuration load. For every marginal, the sum of all configuration and pool counts must equal the same real vector $x=(x_w)_{w\in\mathcal W}$. Any common integer packing gives a feasible point. We use \cref{lem:carry} for the configuration constraints and ordinary linear inequalities for the pools.

The joint rounding proceeds in two steps. First, we select integer weights for the mixed bins and the pools in a single flow problem, so the total count of each type is rounded only once per marginal. Second, we pack the selected pool atoms in the bins of their group. We use different orders for this last step according to the objective.

\begin{lemma}\label{lem:slot}
Given a feasible common count vector $x$, each marginal admits integer local packings and integer pool multisets with the following properties. Before deleting atoms, every type has total count between $\lfloor x_w\rfloor$ and $\lceil x_w\rceil$. There are at most $P_k$ mixed bins in each group; pure configurations are unchanged. At most one atom is deleted at each mixed bin or nonempty pool. In each of these nodes, if the original expected mass was $A$ and the maximum eligible weight was $v$, the remaining integer mass $A'$ satisfies
\begin{equation}\label{eq:slot}
0\le A-A'\le 2v.
\end{equation}
The procedure takes polynomial time in the formulation size and an upper bound on $\sum_w x_w$.
\end{lemma}
\begin{proof}
Fix the local total count vector within each group of each marginal. Taking a basic feasible solution as above gives at most $P_k$ mixed bins in that group. This preserves the expected local load, so the pool capacity and common counts remain valid.

Keep all pure configurations. The remaining nodes consist of the mixed bins and group pools. In each node, sort the weights in nonincreasing order, with a type of fractional count $y$ occupying an interval of length $y$ on the count axis. Divide the axis into slots of length one, except possibly the final slot. Join a type to a slot when the intersection of their intervals has positive length. Require every full slot to have one matched atom and the last partial slot to have at most one. For each type constrain the total matched count across these nodes between the floor and ceiling of its fractional count. The fractional counts of the intersections satisfy the constraints. The network has integer lower and upper capacities, hence it has an integer feasible flow. Adding the pure configurations, whose counts are integers, gives the claimed total counts. This is the slot rounding of \cite{ST93} applied jointly to all groups in a marginal.

For a node of expected mass $A$, delete the weight assigned to its first slot, if any. A matched weight in any later slot is at most the fractional mass in the preceding full slot. Thus the remaining mass is at most $A$. Conversely, the weight assigned to a full slot is at least the fractional mass of the next slot (if there is one). Summing gives a mass of at least $A-v$ before the first-slot deletion and at least $A-2v$ afterwards. This proves \eqref{eq:slot}. In particular every local integer packing fits within its former expected load. The number of slots is bounded by the total count cap plus the number of nodes; flow and path decompositions take polynomial time.
\end{proof}

\begin{lemma}\label{lem:group-round}
Let all residual marginals have mass $r$, and put $v_k=\min(a,u_k)$. One can reserve ordinary slack of mass $r-\sum_w wx_w$ in each marginal and find a common integer packing of a submultiset of the weights with counts $\lfloor x_w\rfloor$. The remaining error capacities, denoted by $r^{\mathrm{err}}_{ij}$, satisfy for all $t>0$,
\begin{equation}\label{eq:local-envelope}
 \sum_j\min(r^{\mathrm{err}}_{ij},t)\le 3\sum_k P_k\min(z_k,t)+\sum_{k:n_k>0}(2n_k+3)\min(v_k,t)+\sum_{w\in\mathcal W}\min(w,t).
\end{equation}
The running time is polynomial in the same quantities as in \cref{lem:slot}.
\end{lemma}
\begin{proof}
Apply \cref{lem:slot} to each marginal. In a bin, write $A_j$ and $A'_j$ for its expected and integer local loads. Keep $A_j-A'_j$ aside as error capacity. In the capacities $p_j-A_j$ reserve ordinary slack with total mass equal to the pool capacity minus the original fractional pool load $F_k$. The working capacities of the pool now sum to $F_k$. Pack its remaining integer atoms in nondecreasing order by next-fit. Their total mass is at most $F_k$ by \eqref{eq:slot}. In a group of $n_{i,k}$ bins at most $n_{i,k}$ atoms are unplaced. The unused working capacity has mass at most $(n_{i,k}+2)v_k$ and support at most $n_{i,k}$, giving a truncated bound $(n_{i,k}+2)\min(v_k,t)$.

Remove any count exceeding $\lfloor x_w\rfloor$ (at most one atom per type). Let $\mathcal S_x$ be the multiset of floor counts and $\mathcal M_i$ its missing submultiset in marginal $i$. The deficit in each type is at most the number of atoms of that type lost in the first-slot deletions and pool packing. Consequently
\begin{equation}\label{eq:local-deficit}
 |\{w\in\mathcal M_i:w\ge t\}|\le\sum_k P_k\mathbf1_{\{z_k\ge t\}}+\sum_{k:n_k>0}(n_k+1)\mathbf1_{\{v_k\ge t\}}.
\end{equation}
Apply \cref{lem:delete} to obtain the common retained multiset $\mathcal S_x\setminus\mathcal D$. Ordinary slack stays reserved; its total mass is $r-\sum_w wx_w$. All other unused capacity is error capacity of the same total mass across marginals. The local load losses contribute at most $2\sum_kP_k\min(z_k,t)$ to its truncated mass. The pool losses contribute $\sum_{k:n_k>0}(n_k+2)\min(v_k,t)$, the excess count deletions at most $\sum_w\min(w,t)$, and the common deletion at most the envelope in \eqref{eq:local-deficit} integrated against the increments of $w\mapsto\min(w,t)$. This yields \eqref{eq:local-envelope}.
\end{proof}

\begin{lemma}\label{lem:group-power}
Suppose $\alpha>1$, and each bin in group $k$ has capacity at least $l_k\ge2u_k$. The same configuration LP has an integer common partial source of power sum at least
\begin{equation}\label{eq:group-power}
 \sum_w x_w w^\alpha-\sum_k P_k z_k^\alpha-\sum_{k:n_k>0}v_k^\alpha-\sum_w w^\alpha
 -\frac{2\alpha}{\alpha-1}\sum_k\frac{u_k}{l_k}\sum_w\lceil x_w\rceil w^\alpha,
\end{equation}
where $v_k=\min(a,u_k)$. The running time is polynomial in the formulation and the count cap.
\end{lemma}
\begin{proof}
After \cref{lem:slot}, pack each integer pool in nonincreasing order, trying all its bins before declaring failure. At the first failure discard that atom and the remaining suffix of the pool. Ordinary slack need not be reserved here. The failed atom has weight $v\le v_k$. All residual capacities in its group are less than $v$. The total unplaced mass is at most their sum: the pool mass before packing does not exceed the original pool capacity and the local loads only decreased. Thus for a threshold $0<t\le v$, the number of unplaced atoms of weight at least $t$ is at most $n_{i,k}v/t$.

At this failure every bin has used mass at least $l_k-v\ge l_k/2$. Each of its packed atoms has weight at least $v$, by the definition of local types and the descending order of pool packing. All packed counts are bounded by $\lceil x_w\rceil$. It follows that
\[
 n_{i,k}\le\frac{2}{l_k}\sum_{w\ge v}w\lceil x_w\rceil.
\]
For $t\le v_k$, the number of unplaced atoms of weight at least $t$ is therefore bounded, uniformly over marginals, by
\begin{equation}\label{eq:descending-envelope}
 \frac{2}{l_k t}\sum_{w\ge t} w\min(u_k,w)\lceil x_w\rceil.
\end{equation}
For $t>v_k$ it is zero. This includes groups where packing succeeds, for which the count is zero at every threshold.

As in \cref{lem:group-round}, delete excess counts and use the common deletion rule on the missing submultisets of the floor counts. Besides the failed pool suffixes, the missing atoms are at most $P_k$ weights of size at most $z_k$ and one weight at most $v_k$ per nonempty group. For the suffixes, integrate their common upper bound against $\alpha t^{\alpha-1}\,dt$. Extending the integral to $u_k$ and interchanging the finite sum and the integral gives
\begin{align*}
 \int_0^{u_k}\frac{2\alpha t^{\alpha-2}}{l_k}\sum_{w\ge t}w\min(u_k,w)\lceil x_w\rceil\,dt
 &=\frac{2\alpha}{(\alpha-1)l_k}\sum_w w\min(u_k,w)^\alpha\lceil x_w\rceil\\
 &\le\frac{2\alpha u_k}{(\alpha-1)l_k}\sum_w w^\alpha\lceil x_w\rceil.
\end{align*}
The last inequality holds separately for $w\le u_k$ and $w>u_k$, using $\alpha>1$. By \cref{lem:delete}, the tail count of the common deletion is the maximum of the missing counts over marginals. The layer-cake identity
\[
 \sum_{w\in\mathcal D}w^\alpha=\int_0^\infty \alpha t^{\alpha-1}|\{w\in\mathcal D:w\ge t\}|\,dt
\]
and the three count bounds (mixed bins, first pool slots, and failed suffixes) give the corresponding three deletion terms in \eqref{eq:group-power}. Passing from $x$ to its floor counts loses at most $\sum_w w^\alpha$. This proves \eqref{eq:group-power}. Unused capacities can be filled greedily; for $\alpha>1$, adding atoms and merging coincident outcomes can only increase the retained power sum.
\end{proof}

\subsection{Exact count enumeration}\label{sec:head}
For a finite list of $d$ types with integer counts at most $C_{\max}$, the ordinary count-vector dynamic program tests feasibility in $(C_{\max}+1)^{O(d)}\poly(L)$ time, retaining a witness. We will use this for the finite head of a general concave cost. For entropy we use a finer enumeration that permits a bounded amount of splitting, developed in the next section.

\section{Approximation schemes for R\'enyi entropies}\label{sec:entropy}
We prove \cref{thm:renyi} using the same count enumeration and configuration rounding for all positive orders. We work on a fixed interval $0<\alpha_0\le\alpha\le\alpha_1<\infty$. Constants in this section may depend on the endpoints. Natural logarithms are used in the auxiliary costs.

\subsection{Shifted costs and local repairs}
For $0\le w\le a\le1$, define
\[
 g_{\alpha,a}(w)=\begin{cases}
 \dfrac{w^\alpha-a^{\alpha-1}w}{1-\alpha}, &\alpha\ne1,\\[1mm]
 w\ln(a/w), &\alpha=1,
 \end{cases}\qquad g_{\alpha,a}(0)=0.
\]
These functions are nonnegative and concave on $[0,a]$. Their ratios to $w$ are nonincreasing. Changing the reference $a$ changes only a linear term in $w$, so it does not change the difference in cost between two sources of the same total mass on which both functions are defined. In particular, differences in $\sum_w g_{\alpha,1}(w)$ give the correct order of the R\'enyi objective.

Put $S_\alpha(q)=\sum_{w\in q}w^\alpha$, including $S_1(q)=1$ for a complete source. If two complete sources have $\sum_w g_{\alpha,1}(w)$ differing by $\Delta$, their R\'enyi entropy difference is
\begin{equation}\label{eq:renyi-conversion}
 \frac{\ln(1+(1-\alpha)\Delta/S_\alpha(q))}{(1-\alpha)\ln2},
\end{equation}
with the limit $\Delta/\ln2$ at $\alpha=1$, where $q$ is the comparison source. Consequently an increase of at most $c\varepsilon S_\alpha(q)$ in the shifted cost gives an entropy increase of at most $\varepsilon$ for a sufficiently small $c>0$ depending only on $\alpha_0,\alpha_1$. This follows from $|\ln(1+z)|\le2|z|$ for $|z|\le1/2$; if the cost difference is negative, the entropy does not increase.

Let $\mu=\min\{\alpha_0,1\}/2$. The mean value theorem in the exponent implies, uniformly for $v\in(0,1]$,
\begin{equation}\label{eq:shifted-bound}
 0\le g_{\alpha,1}(v)\le v^{\min\{\alpha_0,1\}}\ln(1/v)\le C v^\mu.
\end{equation}
Since $g_{\alpha,a}(av)=a^\alpha g_{\alpha,1}(v)$, we have
\begin{equation}\label{eq:shifted-int}
 \int_0^a \frac{g_{\alpha,a}(w)}w\,dw\le a^\alpha\int_0^1 v^{\min\{\alpha_0,1\}-1}\ln(1/v)\,dv\le C a^\alpha.
\end{equation}
Thus, if a repair has mass at most $n_*a$ and at most $n_*$ residual bins per marginal, its capped greedy cost in $g_{\alpha,a}$ is at most $Cn_*a^\alpha$. The original deleted weights, if all at most $a$, have nonnegative $g_{\alpha,a}$-cost. Since the mass of the repair equals that of the deleted weights, \cref{lem:prefix} and \eqref{eq:shifted-int} yield the following bound on the increase of the original shifted cost when a placement of the large weights is changed:
\begin{equation}\label{eq:entropy-prefix}
 \Delta\le C R(a)a^\alpha,
\end{equation}
where $R(a)$ denotes the number of weights larger than $a$.

\subsection{Discretizing probabilities}
Choose a power of two $K\ge2$. The dyadic grid consists of
\[
 \mathcal W_K=\{j2^{-e}: K\le j<2K,\ e\in\Z,\ j2^{-e}\le1\}.
\]
For a positive weight $w$, let $w'$ be its largest grid weight not exceeding $w$. Then $0\le w-w'\le w/K$. Repeatedly split off the largest grid weight from the remaining mass, until the remainder is below a specified positive cutoff. The last remainder can be retained without discretizing it. Each original weight is replaced by a refinement, so all marginal packings remain feasible.

For any probability vector $v$ and any $w\le1$, we have the exact identity
\begin{equation}\label{eq:refine}
 \sum_j g_{\alpha,1}(wv_j)-g_{\alpha,1}(w)=w^\alpha\sum_j g_{\alpha,1}(v_j).
\end{equation}
At each binary split in the preceding construction the smaller fraction is at most $\rho=1/K$. The cost of this binary split on a normalized atom is at most $C\rho^{\min\{\alpha_0,1\}}(1+\ln(1/\rho))$, by \eqref{eq:shifted-bound} applied to the smaller fraction and the bound $-\ln(1-\rho)\le2\rho$ for the other fraction. Successive remainders are at most $\rho^j w$. By \eqref{eq:refine}, the total increase of the shifted cost for refining $w$ is at most
\[
 Cw^\alpha\rho^{\min\{\alpha_0,1\}}(1+\ln(1/\rho))\sum_{j\ge0}\rho^{j\alpha_0}.
\]
For a fixed $\alpha<1$ the binary cost is at most $\rho^\alpha/(1-\alpha)$; for a fixed $\alpha>1$ it is at most $\alpha\rho/(\alpha-1)$. For $\alpha=1$ it is $O(\rho\ln(1/\rho))$. It follows that for any sufficiently small auxiliary precision $\eta>0$ the increase in the shifted cost of a complete source $q$ is at most $\eta S_\alpha(q)$, with a choice of $K$ satisfying
\begin{equation}\label{eq:K}
 K=\begin{cases}
 O_\alpha(\eta^{-1/\alpha}), &\alpha<1\text{ fixed},\\
 O(\eta^{-1}\log(2/\eta)), &\alpha=1,\\
 O_\alpha(\eta^{-1}), &\alpha>1\text{ fixed}.
 \end{cases}
\end{equation}
For a variable order in the compact interval it suffices to take $K$ depending only on $\eta,\alpha_0,\alpha_1$ by the uniform bound above. The number of grid types in any interval $[2^{-A}b,b]$ is $O(K(A+1))$. Also, $\sum_{w\in\mathcal W_K:\, w\le a}w\le4Ka$, by summing the upper endpoints of consecutive dyadic bands.

\subsection{Rounding counts by binary refinement}\label{sec:binary-head}
For a threshold $a$ and upper scale $b$, the head types in $\mathcal W_K\cap(a,b]$ are a disjoint union of chains: for each integer mantissa in $[K,2K)$, its successive weights differ by a factor two. A refinement in a chain may split a weight into two weights of half its size. A split at the last head type produces two weights at most $a$; these are set aside as tail atoms. The grid of counts is $\mathcal G\subseteq[0,C_{\max}]\cap\Z$, where $C_{\max}=\lfloor1/a\rfloor$. Include zero and choose the grid so that rounding a count $c$ down gives $[c]\ge(1-\sigma_0)c$, with $|\mathcal G|=O(\log(2C_{\max})/\sigma_0)$. This is obtained by listing the small integers exactly and then increasing them in geometric steps.

\begin{lemma}\label{lem:binary-head}
Let $d=|\mathcal W_K\cap(a,b]|$ and let $h_T$ be an upper bound on the heights of balanced binary trees of eligible bins in the marginals. For $\eta>0$ one can enumerate a common family of grid count vectors, each with a legal packing in every marginal, in time
\[
 \left(O\left(\frac{(h_T+2)\log(2C_{\max})}{\eta}\right)\right)^{O(d)}\poly(L).
\]
For any feasible comparison head on these types there is an enumerated vector obtainable from it by binary refinements within the chains and setting aside the bottom-level pieces of size at most $a$. Including those pieces, the increase in the shifted cost is at most $\eta S_\alpha(S)$, where $S$ is the original comparison head. This holds uniformly for $\alpha$ in a fixed compact subinterval of $(0,\infty)$.
\end{lemma}
\begin{proof}
Choose $\sigma_0=c\eta/(h_T+2)$ with a sufficiently small constant $c$ depending on the order interval. Define a rounding operation on a count vector as follows. In each chain process the types from largest to smallest. Round the current count down to $\mathcal G$ and split all excess atoms into halves of the next type. At the final head type discard these halves from the stored count vector. This preserves a witness packing of the remaining atoms. Use this operation at the internal nodes of the balanced tree when combining child states. At a leaf list every grid vector whose mass fits. Thus the rounding of any legal head in a single bin is among the leaf states. Each state has a witness, and the computation uses $|\mathcal G|^{O(d)}\poly(L)$ time.

To define the final family, use cumulative masses separately for each chain. Write its weights as $w_j=w_0 2^{-j}$, $0\le j\le J_{\mathrm{chain}}$. For two integer count vectors $c,z$ on the chain, a partial refinement of $c$ can realize $z$ exactly when
\begin{equation}\label{eq:chain-domination}
 \sum_{l=0}^j w_l z_l\le\sum_{l=0}^j w_l c_l\qquad(0\le j\le J_{\mathrm{chain}}).
\end{equation}
Necessity follows because no splitting moves mass to a larger weight. For sufficiency, at type $j$ retain $z_j$ atoms and split the rest. The available count is an integer, since $w_l/w_j=2^{j-l}$ for $l\le j$; the inequality guarantees it is at least $z_j$. At the bottom, split the remainder into halves. This construction also recovers a placement of the retained atoms from any packing of $c$.

Enumerate all grid vectors $z$ for which, for every marginal $i$, there is one stored root vector $y_i$ such that \eqref{eq:chain-domination} holds for $z$ against $y_i$ on every chain. Test this condition independently in each marginal, using the common space of count vectors. The splitting construction recovers the witness from the chosen $y_i$. Enumerating the vectors and testing all root states uses the stated number of states.

We prove the approximation property. Fix a comparison head with count vector $c$. In one chain write $m_j=w_jc_j$ for its mass at type $j$ and $C_j=\sum_{l\le j}m_l$ for its cumulative mass. Apply the tree rounding to its given packing in marginal $i$, producing a root vector of cumulative masses $Y_{i,j}$. Let $\Delta_{i,j}=C_j-Y_{i,j}\ge0$ and $\Delta_{i,-1}=0$. This deficit is precisely the total mass moved from type $j$ to type $j+1$ during the rounding. At any one depth of the tree, the total mass available at type $j$ across the disjoint subtrees, including incoming halves from type $j-1$, is at most $m_j+\Delta_{i,j-1}$. Each rounding moves at most a fraction $\sigma_0$ of this mass down the chain. Summing over depths, including the leaf rounding, gives
\[
 \Delta_{i,j}\le\sigma_0(h_T+1)(m_j+\Delta_{i,j-1}).
\]
Put $\Delta_j=\max_i \Delta_{i,j}$ and $\Delta_{-1}=0$. The same recurrence holds with $\Delta_j$ in place of $\Delta_{i,j}$. The cumulative minimum $\overline Y_j=\min_iY_{i,j}=C_j-\Delta_j$ is nondecreasing. Since each $Y_{i,j}$ is a multiple of $w_j$, so is their minimum; hence $(\overline Y_j-\overline Y_{j-1})/w_j$ is a nonnegative integer, with $\overline Y_{-1}=0$. Apply the rounding operation once to this common vector, obtaining grid counts $z$ with cumulative masses $Z_j$. Write $\Delta'_{j}=\overline Y_j-Z_j$ and $\Delta'_{-1}=0$. Since the mass of the common vector at $j$ is $m_j+\Delta_{j-1}-\Delta_j$, the one-pass rounding satisfies
\[
 \Delta'_{j}\le\sigma_0(m_j+\Delta_{j-1}+\Delta'_{j-1}).
\]
Thus $C_j-Z_j\le\sigma_0(h_T+2)(m_j+C_{j-1}-Z_{j-1})$. Let $\sigma=\sigma_0(h_T+2)$. Iteration gives
\begin{equation}\label{eq:chain-convolution}
 0\le C_j-Z_j\le\sum_{l\le j}\sigma^{j-l+1}m_l.
\end{equation}
Because $Z_j\le\overline Y_j\le Y_{i,j}$, this grid vector is one of the enumerated states. It is also a partial refinement of the comparison head. The argument applies independently to every chain.

In the full refinement from $c$ to $z$ and bottom pieces, a total mass $C_j-Z_j$ is split into halves at type $j$. By \eqref{eq:refine}, the cost of halving one weight $w$ is $w^\alpha\kappa_\alpha$, where $\kappa_\alpha=(2^{1-\alpha}-1)/(1-\alpha)$ with value $\ln 2$ at $\alpha=1$. Hence the increase for this chain is exactly $\kappa_\alpha\sum_j (C_j-Z_j)w_j^{\alpha-1}$. By \eqref{eq:chain-convolution},
\begin{align*}
 \sum_j(C_j-Z_j)w_j^{\alpha-1}
 &\le\sum_l m_lw_l^{\alpha-1}\sum_{r\ge0}\sigma^{r+1}2^{(1-\alpha)r}\\
 &=\frac{\sigma}{1-\sigma 2^{1-\alpha}}\sum_l c_lw_l^\alpha.
\end{align*}
Choose $c$ small enough that $\sigma 2^{1-\alpha_0}\le1/2$ for $0<\eta<1$. For $\sigma=c\eta$, decreasing $c$ further makes the factor, including $\kappa_\alpha$, at most $\eta$ throughout the order interval. Summing over the chains completes the proof.
\end{proof}

\subsection{A tail approximation lemma}\label{sec:entropy-tail}
\begin{lemma}\label{lem:entropy-tail}
Fix a precision $0<\eta<1$ and a grid parameter $K$ as in \eqref{eq:K}. Let residual marginals of total mass $r$ admit a comparison source $S$ of at most $N_0$ atoms, all at most $a=b2^{-A}$. Here $b\le1$ is dyadic. There are computable integers $h_0$ and $A_0$ such that for $A\ge A_0$ the following holds.
\begin{enumerate}
\item If $b=1$ and either $\alpha\le1$ or $(\alpha-1)\lceil\log_2(2N)\rceil\le1$, choose $\tau<a$ with $N_0\tau\le a$ and $CNa^\alpha(N_0\tau/a)^\mu\le\eta$. The algorithm returns a full tail of shifted cost at most $\sum_{w\in S}g_{\alpha,a}(w)+C\eta(1+S_\alpha(S))$.
\item If $\alpha>1$ and $(\alpha-1)\lceil\log_2(2N)\rceil>1$, set $\delta_\alpha=\eta\min(1,\alpha-1)$ and take $\tau<a$ with $N_0\tau^\alpha\le\delta_\alpha b^\alpha$. The algorithm returns a full tail of power sum at least $S_\alpha(S)-C(\alpha-1)\eta S_\alpha(S)-C\delta_\alpha b^\alpha$.
\end{enumerate}
In both cases the residual marginals are realized exactly. The running time is polynomial in $L,K,N_0,1/a,\log(1/\tau)$ and the bit lengths of the numerical parameters. The thresholds $h_0,A_0$ have the bounds given in the proof.
\end{lemma}
\begin{proof}
Use a dyadic cutoff $\tau<a$ satisfying the relevant bounds and take the types $\mathcal W=\mathcal W_K\cap[\tau,a]$. Refining $S$ on the grid and omitting final remainders of size at most $\tau$ leaves at most $N_0\tau$ mass uncovered. The retained count is at most $N_1=N_0(2+\lceil\log_2(1/\tau)\rceil)$. Impose the constraints
\begin{equation}\label{eq:entropy-lp}
 \sum_w wx_w\ge r-N_0\tau,\qquad \sum_w x_w\le N_1
\end{equation}
on the grouped configuration LP of \cref{sec:local-round}. The truncated comparison source is feasible.

Let $\alpha_* =\min(\alpha_0,1)$ and let $b$ be a dyadic reference scale, with $a=b2^{-A}$ for an integer $A\ge0$. Group capacities into group zero, $p>b/2$, and groups $k\ge1$, $b2^{-k-1}<p\le b2^{-k}$. In group $k$ set
\[
 \ell_k=\left\lceil\frac{3}{\alpha_*}\log_2(k+2)\right\rceil+h_0+2,\qquad u_k=b2^{-k-\ell_k},\qquad z_k=\min(a,b2^{-k}).
\]
Here $h_0$ is a nonnegative integer chosen below. All eligible types are at most $a\le b$, including those in group zero. There are $P_k=O(K(1+\ell_k))$ local types; the lower capacity bound is $l_k=b2^{-k-1}\ge2u_k$. Every nonempty group index is at most the binary length of its smallest positive capacity, up to an absolute constant. Only types in the truncated grid are used.

For low orders and orders close to one, shifted costs give an absolute repair bound in units of the comparison power sum. For other orders above one we bound the lost power sum relative to its natural scale $b^\alpha$. Constants in both bounds may depend on the fixed order interval.

\paragraph{Case (1).} Minimize $\sum_w x_w g_{\alpha,a}(w)$ and round by \cref{lem:group-round}. For $0<v\le a$ and $\beta_\alpha=\min(\alpha,1)$, the mean value theorem gives
\[
 g_{\alpha,a}(v)\le v^{\beta_\alpha}\ln(a/v),\qquad
 I_{g_{\alpha,a}}(v)\le v^{\beta_\alpha}\left(\frac{\ln(a/v)}{\beta_\alpha}+\frac{1}{\beta_\alpha^2}\right).
\]
For $\alpha\le1$ this follows from $(1-(v/a)^{1-\alpha})/(1-\alpha)\le\ln(a/v)$; for $\alpha>1$ use $a^{\alpha-1}(1-(v/a)^{\alpha-1})/(\alpha-1)\le\ln(a/v)$. In both cases $\beta_\alpha\ge\alpha_*$. Apply the capped version of the integral bound in \cref{lem:greedy} to \eqref{eq:local-envelope}. With $v_k=\min(a,u_k)$ the error cost is at most
\begin{equation}\label{eq:entropy-local-error}
 3\sum_kP_k I_{g_{\alpha,a}}(z_k)+\sum_{k:n_k>0}(2n_k+3)I_{g_{\alpha,a}}(v_k)+\sum_w I_{g_{\alpha,a}}(w).
\end{equation}
The first and third terms are bounded by $C K 2^{-\alpha_* A}(A+1)(h_0+1+\log_2(A+2))$. Indeed for $k\le A$ the integral at $z_k=a$ is at most $Ca^{\alpha_*}$, and for $k>A$ it is at most $C2^{-\alpha_* k}(1+k-A)$. Sum these bounds against $P_k=O(K(h_0+1+\log(k+2)))$. The third term follows from the same geometric sum, with at most $K$ types per dyadic band.

For $\alpha\le1$, coarsening $S$ into each residual marginal gives $n_k\le 2^{\alpha(k+1)} S_\alpha(S)$. For $\alpha>1$ use $n_k\le2^{k+1}$ by total mass. Since $I_{g_{\alpha,a}}(v_k)\le C u_k^{\beta_\alpha}(1+k+\ell_k)$ (also when $u_k>a$), the middle term of \eqref{eq:entropy-local-error} is at most
\begin{align*}
 C(1+S_\alpha(S))\sum_{k\ge0}(1+k+\ell_k)2^{-\beta_\alpha\ell_k}
 &\le C(1+S_\alpha(S))(h_0+1)2^{-\alpha_*h_0}.
\end{align*}
Choose $h_0=O(\log(2/\eta))$ and $A_0=\lceil C\log_2(2K(h_0+2)/\eta)\rceil$ so that the first and third terms are at most $\eta$ and the middle term at most $\eta(1+S_\alpha(S))$ for $A\ge A_0$. The retained shifted cost is at most the LP value, since $g_{\alpha,a}$ is nonnegative on the grid. The ordinary slack is completed separately. If $N_0\tau\le a$, its greedy completion consists of at most $N$ atoms of size at most $N_0\tau$. By \eqref{eq:shifted-bound}, its shifted cost is at most $CNa^\alpha(N_0\tau/a)^\mu$. Thus if $\tau$ is small enough to make this bound at most $\eta$, the full tail has shifted cost at most
\begin{equation}\label{eq:entropy-tail}
 \sum_{w\in S}g_{\alpha,a}(w)+C\eta(1+S_\alpha(S)).
\end{equation}
Here grid refinement contributes at most $\eta S_\alpha(S)$ by \eqref{eq:refine}.

\paragraph{Case (2).} Maximize $\sum_w x_ww^\alpha$ and use \cref{lem:group-power}. Denote the LP power sum by $P_{\mathrm{LP}}$. Its ceiling count power sum is at most $P_{\mathrm{LP}}+\sum_w w^\alpha$. The coefficient of this expression in \eqref{eq:group-power} satisfies
\[
 \frac{2\alpha}{\alpha-1}\sum_k\frac{u_k}{l_k}\le\frac{C}{\alpha-1}2^{-h_0}.
\]
Take $h_0$ large enough to make it at most $\delta_\alpha$. The remaining three terms are bounded by
\[
 C K b^\alpha 2^{-\alpha_* A}(A+1)(h_0+1+\log_2(A+2))+Cb^\alpha 2^{-\alpha_*h_0}.
\]
For the mixed bins and the grid sum use the geometric estimates above without the logarithmic integral factor; the pool first-slot term is at most $\sum_k u_k^\alpha$. Increasing $h_0$ to $O(\log(2/\delta_\alpha)+\log(2+1/(\alpha-1)))$ and taking $A_0=\lceil C\log_2(2K(h_0+2)/\delta_\alpha)\rceil$ makes the additive terms, including $\delta_\alpha\sum_w w^\alpha$, at most $\delta_\alpha b^\alpha$ for $A\ge A_0$. The rounded power sum, after greedy completion, is at least $(1-\delta_\alpha)P_{\mathrm{LP}}-\delta_\alpha b^\alpha$.

Grid refinement decreases the comparison power sum by at most $(\alpha-1)\eta S_\alpha(S)$. Omitting remainders loses at most $N_0\tau^\alpha$. If this is at most $\delta_\alpha b^\alpha$, then the LP and rounding give a complete tail with power sum at least
\begin{equation}\label{eq:tail-high-power}
 S_\alpha(S)-C(\alpha-1)\eta S_\alpha(S)-C\delta_\alpha b^\alpha.
\end{equation}
Adding the greedy atoms is valid even if some are larger than $a$. This inequality directly controls the entropy of the full coupling.

Both constructions are polynomial in the count cap, the type count, the maximum bit length of the capacities and grid weights, and the mantissa bound $2K$. The first uses capped completion with at most $N+\lceil1/a\rceil$ atoms and the second uses uncapped completion. Skip any candidate whose LP is infeasible; otherwise complete its residual marginals as described above. Approximate each coefficient to an absolute error small enough that the error of the objective at any feasible point is at most $c\delta_\alpha b^\alpha$ in the second case and $c\eta$ in the first; dividing these tolerances by twice the count cap suffices. These errors can be included in \eqref{eq:entropy-tail} and \eqref{eq:tail-high-power} by increasing their constants.
\end{proof}

\subsection{The threshold and the complete algorithm}\label{sec:entropy-threshold}
Let $q^*$ be an optimal source with at most $N$ atoms, and let $b_{\max}=\min_i\max_j p_{ij}$. Every feasible atom is at most $b_{\max}$. For $\alpha>1$, place a common atom of mass $b_{\max}$ in a largest bin of each marginal (each such bin has capacity at least $b_{\max}$), and complete the remaining equal masses greedily. Since the optimum maximizes the power sum, $S_\alpha(q^*)\ge b_{\max}^\alpha$. For $\alpha\le1$ we have $S_\alpha(q^*)\ge1$. In the first case of the tail lemma, take $b=1$ and $\delta_\alpha=\eta$; then $S_\alpha(q^*)\ge1/2$, since for $\alpha>1$ convexity gives $S_\alpha(q^*)\ge N^{1-\alpha}$. In the second case take $b$ to be the smallest dyadic power at least $b_{\max}$, so $b\le2b_{\max}$ and $b^\alpha\le2^{\alpha_1}S_\alpha(q^*)$.

Consider thresholds $a_j=b2^{-j}$. For any source $q$ with weights at most $b$,
\begin{equation}\label{eq:average-alpha}
 \sum_{j\ge0} a_j^\alpha R(a_j)=\sum_{w\in q}\sum_{j:a_j<w}a_j^\alpha\le\frac{S_\alpha(q)}{1-2^{-\alpha}}.
\end{equation}
Take $A_0$ from \cref{lem:entropy-tail} and $J=\lceil C_0/\eta\rceil$, with $C_0$ a sufficiently large constant. Apply \cref{lem:threshold-average} to $x_j=a_j^\alpha R(a_j)$, $y_j=1$ and $V=S_\alpha(q)/(1-2^{-\alpha})$, using a suitably smaller constant multiple of $\eta$. For some $j\in[A_0,A_0+J]$,
\begin{equation}\label{eq:good-alpha}
 a_j^\alpha R(a_j)\le c_0\eta S_\alpha(q),
\end{equation}
where $c_0$ can be made arbitrarily small by increasing $C_0$. Put $A=A_0+J$ and $a_{\min}=b2^{-A}$. Choose
\begin{align*}
 N_0&=20(N+1)(2+\lceil\log_2(1/a_{\min})\rceil)+\lceil 8/a_{\min}\rceil,\\
 \tau&\le\frac{a_{\min}}{N_0}\left(\frac{\delta_\alpha}{C_3N}\right)^{1/\mu},
\end{align*}
with $\tau$ dyadic within a factor two below the displayed bound, and $C_3$ sufficiently large. This guarantees both truncation conditions of the tail lemma for every candidate. Indeed $N_0\tau/a_j\le(\delta_\alpha/(C_3N))^{1/\mu}$, while $N_0\tau^\alpha\le b^\alpha N_0^{1-\alpha}(\delta_\alpha/(C_3N))^{\alpha/\mu}\le\delta_\alpha b^\alpha$ in the second case.

Refine $q^*$ on the grid to remainders of size at most $a_{\min}$, retaining the remainders as true atoms. The resulting source $q^0$ has at most $N(2+\lceil\log_2(1/a_{\min})\rceil)$ atoms, shifted cost increased by at most $\eta S_\alpha(q^*)$, and $S_\alpha(q^0)\le(1+C\eta)S_\alpha(q^*)$. The head above any candidate threshold consists of grid types. Apply \eqref{eq:good-alpha} to this one source. At the good threshold use \cref{lem:binary-head} to find an enumerated common count vector whose head is obtained by a binary refinement of the original head, with bottom pieces of size at most $a_j$. The total cost increase is at most $\eta S_\alpha(q^0)$. The number of head atoms after this refinement is bounded using their original power sum. More precisely, each halving at weight $w>a_j$ increases the shifted cost by $\kappa_\alpha w^\alpha$, and $\kappa_\alpha$ is bounded below by a positive constant on the order interval. Thus the number of halving operations is at most $C\eta S_\alpha(q^0)/a_j^\alpha$. The refined head count $R'$ satisfies
\[
 a_j^\alpha R'\le a_j^\alpha R(a_j)+C\eta S_\alpha(q^0)=O(\eta S_\alpha(q^0)).
\]
All head descendants including the bottom pieces are larger than $a_j/2$, and therefore there are at most $2/a_j$ such atoms in total.

Choose any witnessing placement of the enumerated head. By \cref{lem:prefix} and \eqref{eq:entropy-prefix}, changing to this placement costs at most $C a_j^\alpha R'=O(\eta S_\alpha(q^0))$. The comparison tail now has weights at most $a_j$, and contains at most $N_0$ atoms: the original refined source contributes at most $N(2+\lceil\log_2(1/a_{\min})\rceil)$, the head descendants at most $2/a_j$, and the prefix repair at most $N+2R'$. Here $R'\le 1/a_j$, so the displayed choice of $N_0$ covers all these terms. The full comparison cost exceeds the optimum in the shifted objective by at most $C\eta S_\alpha(q^*)$, and its power sum is at most $C S_\alpha(q^*)$.

For every enumerated head and threshold, call the tail algorithm on its residual marginals. In the first case \eqref{eq:entropy-tail}, equal residual masses allow us to change the reference in the shifted objective from $a_j$ to one. Since $S_\alpha(q^*)\ge1/2$, the resulting full shifted cost increases by at most $C\eta S_\alpha(q^*)$ above the optimum at the good candidate. In the second case \eqref{eq:tail-high-power}, the comparison shifted-cost increase corresponds to a power loss of at most $C(\alpha-1)\eta S_\alpha(q^*)$. The additional tail power loss is at most $C(\alpha-1)\eta S_\alpha(q^*)+C\delta_\alpha b^\alpha$, which is at most $C'(\alpha-1)\eta S_\alpha(q^*)$ by our choice of $b$. In both cases \eqref{eq:renyi-conversion} gives additive entropy error at most $\varepsilon$ after choosing $\eta=c\varepsilon$ with a sufficiently small interval-dependent constant. Select the feasible full source of smallest estimated entropy and merge repeated outcome labels. All marginals are then exact.

\subsection{Running time and arithmetic}
The head has $O(K(j+1))$ types. Eligible bins have capacities larger than $a_j$, so each marginal has at most $\min(N,1/a_j)$ of them. The tree height is $O(1+\log(1/a_j))$ and the count cap is at most $1/a_j$. The head enumeration of \cref{lem:binary-head} therefore takes time
\begin{equation}\label{eq:time-alpha}
 2^{O(K(A+1)\log((A+\log(2/b)+2)/\eta))}\poly(L).
\end{equation}
For the second case, we may use the smaller of this height and the height $O(\log(2N))$ to obtain the same bound. All tail computations have time polynomial in $K,N,1/a_{\min},\log(1/\tau)$ and the bit lengths of the input. In particular, the count cap is polynomial in $N2^A$ and the cutoff bit length, because $b\ge1/N$ in both cases. Thus these computations add at most $2^{O(A+\log K+\log(2/\eta))}L^{O(1)}$ to the total running time for fixed orders. For variable orders in the second case, $\log_2(1/\delta_\alpha)$ is $O(\log(2/\eta)+\log\log(2N))$.

For each fixed order, $h_0=O_\alpha(\log(2/\eta))$, $A=O_\alpha(1/\eta+\log(2K/\eta))$, and $K$ is given by \eqref{eq:K}. In the first case $b=1$, so \eqref{eq:time-alpha} is $2^{O(K(A+1)\log((A+2)/\eta))}L^{O(1)}$. In the second case $\log(2/b)=O(\log(2N))$. We use the elementary estimate, for any fixed polynomial $P$ and integer $d\ge1$,
\begin{equation}\label{eq:absorb}
 P(v)(1+\log y)^d\le O(y)+O_{P,d}(P(v)(1+\log v)^d)\quad(v\ge2,\ y\ge1).
\end{equation}
For $y\le v^c$ the second term bounds the left-hand side, and for $y>v^c$ choose the constant $c$ sufficiently large to make it at most $O(y)$. Applying this with $v=\max(2,1/\eta)$ and $y=\log(2L)$ to \eqref{eq:time-alpha} absorbs the dependence on $\log\log N$ in the exponent into a fixed polynomial factor in $L$. For every fixed order the final bound is $2^{\widetilde O_\alpha(K/\eta)}L^{O(1)}$. In particular the precision exponent for $\alpha<1$ is $1+1/\alpha$. For a variable order, $A=O_{\alpha_0,\alpha_1}(1/\eta+\log(2K/\eta)+\log\log(2N))$ in the second case; expanding \eqref{eq:time-alpha} and applying \eqref{eq:absorb} again gives $F_{\alpha_0,\alpha_1}(1/\eta)L^{O(1)}$.

All capacity arithmetic is rational. At rational orders, powers and logarithms of positive rational numbers can be evaluated to the required accuracy in polynomial bit time. Division by $1-\alpha$ in the shifted objective or entropy costs at most its binary input length in additional precision. The lower bound $b\ge1/N$ ensures the coefficient accuracies above need only polynomially many bits. The parameter choices can use dyadic or integer upper bounds on the displayed real expressions. Finally evaluate the candidate entropies within a sufficiently small fraction of $\varepsilon$, reserving this fraction in the error budget. This proves \cref{thm:renyi}.

\section{Fine-grained hardness for finite positive orders}\label{sec:eth}
Fine-grained lower bounds for approximation schemes in scheduling were established in \cite{CJZ18,CTV26}. Starting from the gap formula and index labels of Chen, Tao and Verschae \cite{CTV26}, we build a numerical packing gap with a lower bound on the number of extra pieces needed to make all bins exact. Our construction uses their unique-sum index labels together with independent count and subtype fields.

\begin{lemma}\label{lem:numerical-eth}
Assume ETH. For arbitrarily small fixed $\theta>0$, there is a constant $c>0$ independent of $\theta$ and a polynomial-time reduction from an ETH-hard gap problem on $n$ variables to positive integers $v_1,\ldots,v_l,B,M$ with $\sum_j v_j=MB$, $l=\Theta(M)$, $v_j=\Theta(B)$ uniformly in $j$, and $M,B=n^{1+o(1)}$. The following hold.
\begin{enumerate}
\item In a YES instance the jobs can be grouped into $M$ bins whose loads are in $\{B-2,B,B+2\}$, with at most $C\theta n$ nonzero deviations, for an absolute constant $C$.
\item In a NO instance any integer splitting and packing into $M$ bins of capacity $B$ has at least $cn$ additional pieces, measured by $E=\sum_j(k_j-1)$, where job $j$ is split into $k_j$ positive integer pieces.
\end{enumerate}
The underlying gap problem admits no $2^{O(n^{1-\delta})}$-time algorithm for any fixed $\delta>0$ under ETH.
\end{lemma}
\begin{proof}
We use two ingredients from \cite{CTV26}: their bounded-occurrence gap formula and their integer sets with unique adjacent and linked sums. We give the numerical reduction explicitly. The formula has $n$ variables $z_i$, a partition of them into $n/3$ three-literal clauses, and $n$ consistency clauses $z_i=z_{\pi(i)}$ for a permutation $\pi$. The first clauses can be indexed by centers $\ell=2,5,\ldots,n-1$, with variable indices $\ell-1,\ell,\ell+1$. The signs in these clauses are arbitrary. The gap formula lemma in the hardness section of \cite{CTV26} excludes $2^{O(n^{1-\delta})}$-time algorithms under ETH for distinguishing at most $\theta n$ unsatisfied clauses from at least $c_0n$, for arbitrarily small fixed $\theta>0$ and an absolute $c_0>0$.

Their unique-adjacent-sum and linked-unique-sum constructions give distinct positive integer variable labels $\xi_i$ and chains of positive integer link labels $\xi_{i,1},\ldots,\xi_{i,\omega}$, where $\omega=O(\log n/\log\log n)$. All link labels are distinct and disjoint from the variable labels (the link construction uses additional digits). The labels are bounded by $n^{1+o(1)}$ and can be constructed in polynomial time. The following are the properties we need:
\begin{enumerate}
\item $2\xi_i=\xi_j+\xi_k$ implies $j=k=i$, and $3\xi_i=\xi_j+\xi_k+\xi_l$ implies $j=k=l=i$.
\item $\xi_i+\xi_{i+1}=\xi_j+\xi_k$ implies $\{j,k\}=\{i,i+1\}$.
\item Each consecutive pair in the chain $\xi_i,\xi_{i,1},\ldots,\xi_{i,\omega},\xi_{\pi(i)}$ has a sum unique among unordered pairs of variable and link labels.
\end{enumerate}
These properties follow from the adjacent-sum injection and linked-sum set lemmas in the integer-set construction of \cite{CTV26}; the linked-sum lemma uses the variable labels of the adjacent-sum lemma. We use the first two only on variable labels.

There are eleven main-job subtypes: $\mathrm{V}_{+,1},\mathrm{V}_{+,2},\mathrm{V}_{-,1},\mathrm{V}_{-,2}$, $\mathrm{TR}_a,\mathrm{TR}_b,\mathrm{TR}_c,\mathrm{TR}_d$, $\mathrm{LN}$ (link), $\mathrm{CL}$ (clause), and $\mathrm{DM}$ (dummy). Each main job has a subtype, an integer index label and a truth label $0$ or $1$. Assign distinct subtype numbers $r=0,\ldots,10$ in the order just listed. In the following table, the two entries give the integer truth contributions of a main job.
\begin{center}
\begin{tabular}{@{}lcc@{}}
\toprule
Job family & label $1$ & label $0$\\
\midrule
Variable, link, dummy & $2$ & $4$\\
Truth-assignment & $3$ & $2$\\
Clause & $4$ & $2$\\
\bottomrule
\end{tabular}
\end{center}
For each variable $i$, create both truth versions of each of its four variable and four truth-assignment subtypes, with index label $\xi_i$. For each link label create two link jobs with that index, one of each truth version. For each clause center $\ell$, create three clause jobs of index $\xi_\ell$, one with truth label $1$ and two with label $0$. Create $4n/3$ dummy jobs with label $1$ and $2n/3$ with label $0$, all of index zero.

We next specify gap jobs by their designated lists of two or three main jobs, omitting truth labels, and a required total truth contribution. The notation $\mathrm{V}_{i,\iota,j}$ denotes subtype $\mathrm{V}_{\iota,j}$ with index $\xi_i$, and $\mathrm{TR}_{i,a},\ldots,\mathrm{TR}_{i,d}$ denote truth-assignment subtypes of index $\xi_i$. Let $\mathrm{LN}_{i,j}$ have index $\xi_{i,j}$, $\mathrm{CL}_\ell$ index $\xi_\ell$, and $\mathrm{DM}$ index zero. For each variable $i$ use the following four truth-assignment gaps, all with required contribution $8$:
\[
 (\mathrm{V}_{i,+,1},\mathrm{TR}_{i,a},\mathrm{TR}_{i,c}),\quad (\mathrm{V}_{i,+,2},\mathrm{TR}_{i,b},\mathrm{TR}_{i,d}),\quad
 (\mathrm{V}_{i,-,1},\mathrm{TR}_{i,a},\mathrm{TR}_{i,d}),\quad (\mathrm{V}_{i,-,2},\mathrm{TR}_{i,b},\mathrm{TR}_{i,c}).
\]
For the occurrence of variable $i$ with sign $\iota$ in clause $\ell$, create a gap $(\mathrm{V}_{i,\iota,1},\mathrm{CL}_\ell,\mathrm{DM})$ with required contribution $8$ and a gap $(\mathrm{V}_{i,-\iota,1},\mathrm{DM})$ with required contribution $6$. For each consistency clause use the gaps
\[
 (\mathrm{V}_{i,+,2},\mathrm{LN}_{i,1}),\quad (\mathrm{LN}_{i,j},\mathrm{LN}_{i,j+1})\ (1\le j<\omega),\quad (\mathrm{LN}_{i,\omega},\mathrm{V}_{\pi(i),-,2}),
\]
all with required contribution $6$. There are $M=(\omega+7)n$ gap jobs in total. Each subtype and index occurs in the designated lists precisely as often as in the main-job multiset: each variable subtype occurs twice, each truth-assignment or link subtype with a fixed index occurs twice, each clause occurs three times, and there are $2n$ dummy occurrences.

We encode these lists with independent count, subtype, index and truth contributions. Put $U_{\mathrm{id}}=1+\max\{\xi_i,\xi_{i,j}\}$, $A_{\mathrm{id}}=100U_{\mathrm{id}}$, $A_{\mathrm{count}}=10A_{\mathrm{id}}5^{11}$, and $B=10A_{\mathrm{count}}$. A main job of subtype number $r$, index $\xi$ and integer truth contribution $t$ has size
\begin{equation}\label{eq:main-tag}
 v=A_{\mathrm{count}}+A_{\mathrm{id}}5^r+20\xi+t.
\end{equation}
For a gap with $d_g$ designated main jobs of subtype numbers $r_1,\ldots,r_{d_g}$, indices $\xi'_1,\ldots,\xi'_{d_g}$ and required contribution $t_g$, make one job of size
\[
 B-d_g A_{\mathrm{count}}-A_{\mathrm{id}}\sum_{l=1}^{d_g}5^{r_l}-20\sum_{l=1}^{d_g}\xi'_l-t_g.
\]
All sizes are positive integers of order $B$, with each gap job larger than $B/2$. In fact every main job is between $A_{\mathrm{count}}$ and $1.03 A_{\mathrm{count}}$, and $d_g\le3$. The count and index contributions cancel between the designated lists and all main jobs. The total truth contribution of the main jobs is
\[
 (4\cdot6+4\cdot5)n+8n/3+16n/3+6\omega n=(52+6\omega)n.
\]
The total required truth contribution is $32n+8n+6n+6(\omega+1)n=(52+6\omega)n$. Consequently the sum of all job sizes is $MB$. Both $M$ and $B$ are at most $n^{1+o(1)}$. Since $M\ge n$ and the variable labels are distinct, we also have $B\ge n$. The number of jobs is $\Theta(M)$.

Consider an exact bin containing a whole gap job and otherwise whole main jobs. It has no second gap job. Let $d$ be the number of main jobs in it. The designated total of main-job sizes lies between $d_g A_{\mathrm{count}}$ and $(d_g+1)A_{\mathrm{count}}$. If $d>d_g$, the total is at least $(d_g+1)A_{\mathrm{count}}$; if $d<d_g$, it is at most $(d_g-1)1.03 A_{\mathrm{count}}<d_g A_{\mathrm{count}}$. Thus $d=d_g$. Equality in the bin now gives
\begin{equation}\label{eq:role-digit}
 A_{\mathrm{id}}\left(\sum_{l=1}^d5^{r'_l}-\sum_{l=1}^d5^{r_l}\right)+20\left(\sum_{l=1}^d\xi''_l-\sum_{l=1}^d\xi'_l\right)+\sum_{l=1}^d t'_l-t_g=0.
\end{equation}
The absolute value of the last two terms is less than $A_{\mathrm{id}}$, since at most three indices occur on either side and the truth contributions are bounded. The subtype sums therefore agree, and base-five uniqueness gives the exact subtype multiset. Reduction modulo $20$ gives the required truth sum, because the truth difference has absolute value less than $20$. The index sums then agree. In a truth-assignment gap the required index sum is $3\xi_i$, so all three indices equal $\xi_i$ by property 1. A variable--dummy gap has just one nonzero index. In a clause gap the sum is $\xi_i+\xi_\ell$, which is either twice the same index or an adjacent sum; properties 1 and 2 determine the two indices. The clause index is a center modulo three, so the roles cannot be exchanged. Each consistency gap has a designated adjacent pair along one of the linked chains, and property 3 fixes that pair. Thus all the designated roles and indices are recovered from a single exact bin.

\paragraph{Completeness.} Given a truth assignment, use the designated lists as bins. In the four truth-assignment gaps of variable $i$, set the labels of all three jobs in each gap to $1-z_i$ for a positive variable subtype and to $z_i$ for a negative subtype. Each truth-assignment subtype then uses its two opposite versions, and every bin has truth contribution $8$. The unused variable jobs have label $z_i$ for positive subtypes and $1-z_i$ for negative ones. On a consistency chain, use the unused positive variable job at the first endpoint. Assign the two versions of each internal link so that consecutive jobs in each pair have opposite truth labels, up to the last gap. This is possible because there are two opposite versions of each link. The last unused link label is $z_i$, so its sum with $1-z_{\pi(i)}$ is one precisely when the consistency clause holds. Every earlier gap has contribution $6$; the last gap has contribution $6$ or $6\pm2$.

In each three-literal clause put the true clause job with a true literal job if possible, and otherwise with any of the three literal jobs. The other two clause jobs are false. In a clause gap with a false clause job, use the dummy version opposite to the literal job. In a clause gap with a true clause job use a true dummy. At the associated variable--dummy gap use the version opposite to the remaining variable job, except that if a true clause job was paired with a false literal job, use a true dummy. A variable receiving a false clause job uses exactly one true dummy across its two gaps; one receiving a true clause job uses two. Thus the total number used is $n+n/3=4n/3$, as required. Direct substitution in the table shows that all these gaps have their required contribution except for a true clause job paired with a false literal job. That clause gap has excess $2$, and its variable--dummy gap has deficit $2$. Hence the load deviations are $\pm2$ or zero, with at most twice the number of unsatisfied clauses being nonzero. This proves the YES property.

\paragraph{Soundness.} In an exact bin the truth sum in \eqref{eq:role-digit} forces three equal labels in a truth-assignment gap, opposite labels in a two-job gap, and in a clause gap only the triples $(1,1,1),(1,0,0),(0,0,1)$ (in the order variable, clause, dummy). If all designated gaps of variable $i$ are exact bins containing whole jobs, let $t_{+,1},t_{+,2},t_{-,1},t_{-,2}$ be the four variable labels in the truth-assignment gaps. Each truth-assignment subtype has one copy of each label, so
\[
 t_{+,1}+t_{-,1}=t_{+,2}+t_{-,2}=t_{+,1}+t_{-,2}=t_{+,2}+t_{-,1}=1.
\]
Therefore $t_{+,1}=t_{+,2}=1-z_i$ and $t_{-,1}=t_{-,2}=z_i$ for a unique bit $z_i$. The remaining variable jobs have the corresponding literal labels. If both endpoints and all gaps of a consistency chain are intact, opposite labels in every consecutive pair force the final link label to be $z_i$, so the last gap requires $z_i=z_{\pi(i)}$. If all three variable groups of a clause are intact, its three clause gaps contain the three clause jobs of the given index, one with label $1$. Such a job can be placed only with a true literal. Thus the clause is satisfied.

Now suppose the jobs have been split into positive integer pieces, with $E=\sum_j(k_j-1)$ additional pieces. At most $\sum_{j:k_j\ge2} k_j\le2E$ bins are incident to a split job. There are at most $E$ split gap jobs, and any whole gap job lies alone among gap jobs in its bin. Consequently at most $3E$ gap labels fail to label an exact bin containing only whole jobs. Declare a variable group bad if any of its own gaps or any gap of a consistency chain incident to it fails this test. Every gap belongs to at most two such groups. At most $6E$ groups are bad. Assign the decoded bits to the other variables and arbitrary bits to the bad variables. Every clause involving only intact groups is satisfied. Each variable participates in one three-literal clause and two consistency clauses, so at most $18E$ clauses can be unsatisfied. The NO property gives $E\ge c_0 n/18$. This completes the reduction.
\end{proof}

We apply the lemma to the source marginal $p_j=v_j/(MB)$ and the uniform marginal on $M$ states. An integral vertex of the two-marginal transportation polytope is an integer splitting in the scale $1/(MB)$. We compare its entropy with that of $p$.

If a job of integer size $v$ is split into $e+1$ positive integer pieces, the least expensive splitting for any concave minimization objective has sizes $(v-e,1,\ldots,1)$. This follows by moving one unit from a smaller piece of size at least two to a larger piece, which does not increase a concave sum. For $\alpha>1$ it instead does not decrease the convex sum, which is the objective to maximize. Thus the extra unnormalized costs (the loss in the convex case) are bounded below as follows:
\begin{align}
 (v-e)^\alpha+e-v^\alpha&\ge e(1-v^{\alpha-1}),&&0<\alpha<1,\label{eq:low-split}\\
 v\ln v-(v-e)\ln(v-e)&\ge e\ln v,&&\alpha=1,\label{eq:shannon-split}\\
 v^\alpha-(v-e)^\alpha-e&\ge e(v^{\alpha-1}-1),&&\alpha>1.\label{eq:high-split}
\end{align}
The first and last inequalities follow from comparison of the ratio $x^{\alpha-1}$ at $v-e$ and at $v$; the middle follows from $\ln(v-e)\le\ln v$. Since $v=\Theta(B)$, for large instances the respective bounds are at least a positive constant (depending on $\alpha$) times $e$, $e\ln B$, and $eB^{\alpha-1}$.

In a YES instance, the nonzero load deviations of \cref{lem:numerical-eth} are $+2$ and $-2$. Pair overfull and underfull bins and transfer two integer units from one job in each overfull bin to its paired underfull bin. All jobs have size $\Theta(B)$, so this is a valid splitting. It uses at most $C\theta n$ splits of two units. The corresponding unnormalized cost per split is at most $2^\alpha$ for $\alpha<1$, $2(1+\ln B)$ for Shannon, and $2\alpha B^{\alpha-1}$ for $\alpha>1$, by the mean value theorem. In the NO case \cref{lem:numerical-eth} and \eqref{eq:low-split}--\eqref{eq:high-split} give the corresponding lower bounds with $cn$ additional pieces. Choose $\theta$ sufficiently small, depending on the fixed order, so the upper and lower bounds differ by a constant times $n$, $n\ln B$, or $nB^{\alpha-1}$, respectively.

To convert to entropy, for $\alpha\ne1$ we use $\sum_j v_j^\alpha=\Theta_\alpha(MB^\alpha)$ and the monotonicity of the logarithm. If the unnormalized power excess is $\Delta_{\mathrm{pow}}\ge0$ for $\alpha<1$, the entropy increment over $H_\alpha(p)$ is $\ln(1+\Delta_{\mathrm{pow}}/\sum_j v_j^\alpha)/((1-\alpha)\ln2)$. For $\alpha>1$, if the loss is $\Delta_{\mathrm{pow}}$, the increment is $-\ln(1-\Delta_{\mathrm{pow}}/\sum_j v_j^\alpha)/((\alpha-1)\ln2)$. The gap between the YES and NO thresholds therefore has size at least a constant times $n/(MB^\alpha)$ and $n/(MB)$, respectively. For Shannon the unnormalized split cost is divided by $MB\ln2$, giving a gap of order $n\ln B/(MB)$. Thus a common lower bound on the entropy gap, for fixed $\alpha$, is
\begin{equation}\label{eq:hardness-gap}
 n^{-\min\{\alpha,1\}-o(1)}.
\end{equation}
The thresholds and a sufficiently small rational accuracy can be computed from the marginal instance and the constants of the reduction. The power sums and entropy values need only be evaluated to inverse-polynomial accuracy. For any fixed $0<\delta<1/\min\{\alpha,1\}$, an algorithm as in \cref{thm:eth} would distinguish the source gap problem in time $2^{O(n^{1-\min\{\alpha,1\}\delta+o(1)})}\poly(n)$, contradicting its ETH bound. This proves \cref{thm:eth}. In particular, no such order admits an additive FPTAS under ETH. Under $\mathrm P\ne\mathrm{NP}$ alone, the same FPTAS exclusion follows from the strongly NP-hard $3$-Partition reduction of \cite{KSS15}: an infeasible partition forces a nontrivial integer split at a vertex, whose cost in \eqref{eq:low-split}--\eqref{eq:high-split} has an inverse-polynomial normalized entropy gap for polynomially bounded integers.

\section{Approximation schemes for general concave costs}\label{sec:concave}
We now prove \cref{thm:concave}. When only $\Lambda_f<1$ is assumed, fix a rational $\lambda\in(\Lambda_f,1)$. For each fixed $h$, the limsup in \eqref{eq:lambda} gives a finite constant $C_h$ in \eqref{eq:subcritical}. The estimates below use finitely many such constants for each requested accuracy. The probability grid uses a separate dyadic unit in every cost layer, and \cref{lem:carry} gives a formulation for the corresponding configurations.

\subsection{A grid adapted to the cost}
Let $s_k$ be as in \eqref{eq:lambda}. Under either hypothesis of \cref{thm:concave}, the bound for $h=1$ gives $s_k=O_f((k+1)^2)$. We construct strictly decreasing dyadic numbers $b_k=2^{-e_k}$, with $b_0=1$, as follows. For $k\ge1$, scan integers $e\ge0$ and evaluate $f(2^{-e})$ to absolute error at most $4^{-k}/16$. Stop at the first estimate at most $4^{-k}$. Then
\begin{equation}\label{eq:bk}
 \frac{15}{32}4^{-k}\le f(b_k)\le\frac{17}{16}4^{-k}.
\end{equation}
The preceding dyadic has cost greater than $(15/16)4^{-k}$, and $f(x/2)\ge f(x)/2$. The scan stops no later than $\lceil s_{2k+1}\rceil$, because at that point the cost is at most $4^{-k}/2$. Also $e_k\ge s_{2k-1}$. The intervals for $f(b_k)$ in \eqref{eq:bk} are disjoint and ordered, so $e_{k+1}>e_k$. Since $f(x)\ge x$, we have $b_k\le4^{-k}$ for $k\ge1$. This last claim uses the fact that $b_k$ is dyadic and $17/16<2$.

For each fixed $c\ge2$, the inverse-scale bounds imply, for a finite constant $A_c$, respectively
\begin{align}
 b_k/b_{k+c}&\le A_c4^{\lambda k},&&\text{under \eqref{eq:subcritical}},\label{eq:grid1}\\
 b_k/b_{k+c}&\le A_c4^k/(k+2)^\gamma,&&\text{under \eqref{eq:critical}}.\label{eq:grid2}
\end{align}
To check this, for $k\ge1$ use $e_{k+c}-e_k\le s_{2k+2c+1}-s_{2k-1}+1$ and apply the respective bound to the fixed window $2c+2$. The constants absorb $k=0$. The scan and the required cost evaluations take time polynomial in $k$ with an $f$-dependent constant, since $e_k=O_f((k+1)^2)$.

For an atom $w\in(b_{k+1},b_k]$, choose its rounded weight
\[
 w'=b_{k+c}\left\lfloor w/b_{k+c}\right\rfloor.
\]
The divisibility of the dyadic endpoints gives $b_{k+1}\le w'\le w$. The remainder $w-w'$ is less than $b_{k+c}$ and has cost at most $C4^{-c}f(w)$ by \eqref{eq:bk}. Repeat the procedure on the remainder. All the resulting fragments are at most the original atom. Their total cost, including any final unrounded remainder, is at most $f(w)/(1-C4^{-c})$, by summing the geometric bound on the successive remainder costs. For precision $\eta>0$ fix $c=O(\log(2/\eta))$ so that this factor is at most $1+\eta$.

The grid types generated from layer $k$ are multiples of $b_{k+c}$ in $[b_{k+1},b_k]$. The number of types, and the maximum integer mantissa when they are expressed in this unit, are at most $T_k=1+b_k/b_{k+c}$. Equations \eqref{eq:grid1} and \eqref{eq:grid2} bound both quantities. If the refinement is stopped when the remainder is at most $b_J$, then the number of pieces per original atom is at most $e_J+2$. In fact $c\ge2$ and the strict decrease of the dyadic endpoints ensure that the remainder at every step is less than half the preceding weight.

The integral in \cref{lem:greedy} also has a useful estimate. For each $k\ge0$,
\begin{align}
 I_f(b_k)&=\int_0^{b_k}\frac{f(t)}t\,dt\le\sum_{j\ge k}f(b_j)(e_{j+1}-e_j)\ln2\notag\\
 &\le C_1(f)\sum_{j\ge k}(j+1)4^{-j}\le C_2(f)(k+1)4^{-k}.\label{eq:if-bound}
\end{align}
Here both inverse-scale conditions give $e_{j+1}-e_j=O_f(j+1)$ by the fixed-window bounds. A constant in \eqref{eq:if-bound} can be chosen using the bound for a fixed window length.

\subsection{A tail linear program with local configurations}\label{sec:local-lp}
Consider residual marginals of total mass $r\le1$ with a comparison source $S$ consisting of at most $N_0$ atoms, each at most $a=b_A$. Assume for now that $A$ is at least a constant depending only on $f,\eta$. We will construct a tail of cost at most $(1+O(\eta))C_f(S)+O(\eta)$.

Choose a truncation layer $J>A$ large enough that
\begin{equation}\label{eq:trunc-f}
 C NN_0 4^{-J}\le\eta,
\end{equation}
where $C$ is an absolute constant from \eqref{eq:bk}. Include the grid types generated from layers $0,\ldots,J-1$ that are at most $a$. These weights are all at least $b_J$. The refinement of $S$ described above, stopped at $b_J$, has at most $N_1=N_0(e_J+2)$ grid atoms. Its unrounded remainders have total mass at most $N_0b_J$. We seek common real counts $x_w\ge0$ with
\begin{equation}\label{eq:f-lp}
 \min\sum_w x_w f(w),\qquad \sum_w wx_w\ge r-N_0b_J,\qquad \sum_w x_w\le N_1.
\end{equation}
Use the grouped configuration LP of \cref{sec:local-round}, with the following group boundaries.

Group the positive bins of each marginal by $b_{k+1}<p\le b_k$. Choose an integer $h_0$ later. Under \eqref{eq:subcritical} let $\ell_k=\lceil3\log_4(k+2)\rceil+h_0$. Under \eqref{eq:critical} choose a fixed $\xi>0$ with $4+\xi<\gamma$ and let $\ell_k=\lceil(2+\xi)\log_4(k+2)\rceil+h_0$. Set $u_k=b_{k+\ell_k}$. The upper weight bound in group $k$ is $z_k=\min(a,b_k)$.

The number $P_k$ of distinct local types in group $k$ is at most $\sum_{j=\max(0,k-1)}^{k+\ell_k}T_j$. By \eqref{eq:grid1}--\eqref{eq:grid2} there are constants depending only on $f,c,h_0$ such that
\begin{align}
 P_k&\le C 4^{\lambda k}(k+2)^{3\lambda},&&\text{under \eqref{eq:subcritical}},\label{eq:Pk1}\\
 P_k&\le C4^k(k+2)^{2+\xi-\gamma},&&\text{under \eqref{eq:critical}}.\label{eq:Pk2}
\end{align}
For the first estimate sum the geometric series (we may take $0<\lambda<1$). For the second, all indices in the sum are at least $k-1$ and the numerator is bounded by the geometric series ending at $k+\ell_k$. In either case the factor due to $h_0$ is included in the constant.

All local types actually used belong to the truncated grid, so their mantissas are bounded by the largest $T_j$ for $j<J$. The exponents are $O_f((J+c+1)^2)$. Thus \cref{lem:carry} gives formulations of size polynomial in $4^J$ and the input length with exponent independent of the precision. The only groups that need to be constructed are those containing a bin. Their indices and the bits of their boundaries are polynomially bounded in the capacity encoding length: $f(p)\ge p$ implies that the index is at most $O(\log(1/p)+1)$. We construct the global truncated list once and restrict it to the eligible types in each group.

Apply \cref{lem:group-round}, and then \cref{lem:greedy} to the error capacities. Since $I_f$ is nondecreasing, replacing $\min(a,u_k)$ by $u_k$ only increases the bound. With $n_k$ the maximum number of bins in group $k$ over all marginals, the completion costs at most
\begin{equation}\label{eq:f-error}
 3\sum_k P_k I_f(z_k)+\sum_{k:n_k>0}(2n_k+3)I_f(u_k)+\sum_w I_f(w).
\end{equation}

\subsection{Summing the rounding error}\label{sec:sum-f}
We bound the terms in \eqref{eq:f-error}. Combining \eqref{eq:if-bound} with \eqref{eq:Pk1} under the first hypothesis yields
\[
 P_k I_f(b_k)\le C(k+2)^{3\lambda+1}4^{-(1-\lambda)k}.
\]
Under the second hypothesis, \eqref{eq:Pk2} yields $P_k I_f(b_k)\le C(k+2)^{3+\xi-\gamma}$. Both upper bounds are summable because $\lambda<1$ and $4+\xi<\gamma$. Consequently
\begin{equation}\label{eq:dominated}
 \lim_{A\to\infty}\sum_k P_k I_f(\min(b_A,b_k))=0.
\end{equation}
This follows by first taking a sufficiently long finite initial interval of the summable bound, and then making $I_f(b_A)$ small on that interval. When the inverse-scale bounds are effective, the displayed majorants and \eqref{eq:if-bound} give a computable rate for this convergence. Similarly, because the tail includes only types at most $b_A$,
\[
 \sum_w I_f(w)\le\sum_{k\ge\max(0,A-1)} T_k I_f(b_k)\longrightarrow0.
\]
The last convergence follows from \eqref{eq:grid1} or \eqref{eq:grid2} and \eqref{eq:if-bound}. These bounds are uniform in the truncation layer $J$.

To control the pools, write $C_*=C_f(S)$. Every residual marginal is a coarsening of $S$, so its cost is at most $C_*$. Each bin in group $k$ costs at least $f(b_{k+1})\ge c4^{-k}$. Hence $n_k\le C C_*4^k$. For nonempty groups $2n_k+3\le5n_k$. From \eqref{eq:if-bound} we have
\[
 \sum_{k:n_k>0}(2n_k+3)I_f(u_k)\le C(f) C_*\sum_{k\ge0}(k+\ell_k+1)4^{-\ell_k}.
\]
For either choice of $\ell_k$, the series on the right is at most $C(h_0+1)4^{-h_0}$. For the critical case this uses the convergence of $\sum_k(k+2)^{-1-\xi}$, and for the subcritical case the exponent is $-2$ up to smaller terms. Choose $h_0$ depending on $f,\eta$ to make this bound at most $\eta C_*$. Then choose $A_0$ large enough that the first and third terms of \eqref{eq:f-error} are at most $\eta$ together for every $A\ge A_0$, using \eqref{eq:dominated}.

The ordinary slack has mass at most $N_0b_J$. Greedy completion produces at most $N$ weights bounded by this mass. By monotonicity and subadditivity of $f$, its cost is at most $Nf(N_0b_J)\le NN_0 f(b_J)\le\eta$ when \eqref{eq:trunc-f} holds (take $J$ large enough that $N_0b_J\le1$). The retained atoms cost at most the value of the LP, since the costs are nonnegative. The comparison source can be refined with cost at most $(1+\eta)C_*$. We conclude that for every $A\ge A_0$ the tail algorithm produces a source with exact residual marginals and cost at most
\begin{equation}\label{eq:tail-f}
 (1+2\eta)C_*+2\eta.
\end{equation}
LP objectives can be evaluated to absolute error $\eta/(2N_1)$ per coefficient, with $N_1$ from \eqref{eq:f-lp}; this adds at most $\eta$ to \eqref{eq:tail-f}. All the rounding is polynomial time in the LP size and $N_1$, because the slot counts are bounded by the common count cap. Skip infeasible LPs and complete the residual marginals for every feasible solution.

\subsection{The full approximation scheme}
By \cref{lem:prefix}, changing the placement of the atoms above $b_k$ costs at most $4R(b_k)I_f(b_k)$. For a complete source $q$ we have
\begin{equation}\label{eq:sum-count-f}
 \sum_{k\ge0}4^{-k}R(b_k)=\sum_{w\in q}\sum_{k:b_k<w}4^{-k}\le C\sum_{w\in q}f(w).
\end{equation}
For the last inequality, let $k_0$ be the first index with $b_{k_0}<w$. Then $f(w)\ge f(b_{k_0})\ge c4^{-k_0}$, and the remaining geometric sum is at most a constant times $4^{-k_0}$.

Take $A_0$ from the tail theorem and choose $A_1>A_0$ such that
\[
 \sum_{k=A_0}^{A_1}\frac{1}{k+1}>\frac{4CC_2(f)}{\eta},
\]
where the constants are from \eqref{eq:sum-count-f} and \eqref{eq:if-bound}. For every complete source $q$, some $k\in[A_0,A_1]$ then satisfies
\begin{equation}\label{eq:good-f}
 4R(b_k)I_f(b_k)\le\eta C_f(q).
\end{equation}
Indeed, apply \cref{lem:threshold-average} with $x_k=4^{-k}R(b_k)$, $y_k=4C_2(f)(k+1)$ and $V=C C_f(q)$, at accuracy $\eta/C$. The displayed condition on $A_1$ suffices by \eqref{eq:if-bound}. The harmonic series diverges, so such a finite $A_1$ depends only on $f$ and $\eta$.

To prove completeness of the algorithm, refine an optimal source of support at most $N$ using the cost grid, down to remainders at most $b_{A_1}$. The complete comparison source $q^0$ has cost at most $(1+\eta)\OPT_f$ and support at most $N(e_{A_1}+2)$. Every atom above any candidate threshold belongs to the finite grid above that threshold. For each $k\in[A_0,A_1]$ enumerate the exact integer counts of all grid types above $b_k$; each count is at most $1/b_k$. Validate each vector and recover a legal placement independently in each marginal by the exact count-vector dynamic program of \cref{sec:head}. The number of types and the maximum count depend only on $f,\eta$. For the good $k$ from \eqref{eq:good-f} there is a candidate corresponding to the actual head of $q^0$. Changing to the algorithm's placement gives a comparison tail with weights at most $b_k$, by \cref{lem:prefix}, and total cost including the head at most $(1+\eta)C_f(q^0)$. Its support is bounded by $N_0=3N(e_{A_1}+3)$ because the repair adds at most $N+2R(b_k)$ atoms. Enlarge this bound by an absolute constant if necessary. Use this $N_0$ in the tail LP for every candidate and choose $J>A_1$ satisfying \eqref{eq:trunc-f} with $J=O(\log(NN_0/\eta)+A_1)$.

Applying \eqref{eq:tail-f} to the good candidate gives a complete cost at most $(1+O(\eta))\OPT_f+O(\eta)$. Since $f(w)\ge w$, we have $\OPT_f\ge1$. Taking $\eta$ a sufficiently small constant multiple of $\varepsilon$ proves the approximation guarantee. All head enumerations are functions of $f,1/\varepsilon$ times a polynomial in $L$. The number of tail types and their mantissas are at most $F_f(1/\varepsilon)4^J$, with $J=O(\log N)+F_f(1/\varepsilon)$ and an absolute coefficient on $\log N$. All exponent bit lengths are $O_f((J+c+1)^2)$, and all count bounds and LP sizes are polynomial in these quantities with a fixed exponent. The effective assumptions supply computable bounds for the choices of $c,h_0,A_0,A_1$ and for the running time. For a fixed accuracy under the bare condition $\Lambda_f<1$, these choices and the finitely many constants used in their analysis can instead be included in the algorithm. The polynomial exponent in the preceding size estimates is independent of the accuracy. Evaluate final costs with absolute error at most a small fraction of $\varepsilon$ and choose the least. This proves \cref{thm:concave}.

\begin{corollary}\label{cor:regular-scales}
Suppose $f$ satisfies the hypotheses of \cref{thm:concave} and, for some fixed rational $0\le\theta<1$, its inverse scales satisfy $s_{k+1}-s_k=O_f((k+1)^\theta)$. Then the positive algorithm can use a maximum head layer of order $O_{f,\theta}(\varepsilon^{-1/(1-\theta)})$. In particular, for the costs $f_\beta$ of \cref{thm:phase} with $\beta>1/2$, this layer is $O_\beta(\varepsilon^{-\beta/(2\beta-1)})$.
\end{corollary}
\begin{proof}
The increment bound implies $e_{k+1}-e_k=O_f((k+1)^\theta)$ by the bounds on $e_k$ following \eqref{eq:bk}. Summing over intervals in the integral gives
\[
 I_f(b_k)\le C_1(f)\sum_{j\ge k}(j+1)^\theta4^{-j}\le C_2(f)(k+1)^\theta4^{-k}.
\]
Likewise $e_{k+c}-e_k=O_f((c+1)(k+c+1)^\theta)$. Take $c,h_0=O_f(\log(2/\eta))$ in the grid refinement and pool-error bound of \cref{sec:sum-f}. Let $k_0=\lceil C_4(f)(\log(2/\eta))^{1/(1-\theta)}\rceil$ for a sufficiently large constant $C_4(f)$. The grid and local type counts satisfy
\[
 T_k\le 1+2^{O_f((c+1)(k+c+1)^\theta)},\qquad
 P_k\le(\ell_k+2)\max_{\max(0,k-1)\le j\le k+\ell_k}T_j,
\]
where $\ell_k=\lceil3\log_4(k+2)\rceil+h_0$. For $k\ge k_0$, $k+c+\ell_k+1=O_f(k+1)$ and $(c+1)(k+1)^\theta=O_f(\log(2/\eta)(k+1)^\theta)$. By increasing $C_4(f)$, both $T_k$ and $P_k$ are at most $2^k$ for $k\ge k_0$. For $k<k_0$ both are at most $2^{O_f(k_0)}$. In the mixed-bin sum of \eqref{eq:f-error}, the terms with $k\ge k_0$ total at most $C_1(f)\sum_{k\ge k_0}(k+1)^\theta2^{-k}$, which is at most $\eta/4$ for large enough $C_4(f)$. The terms with $k<k_0$ are bounded by $k_0 2^{O_f(k_0)} I_f(b_A)$ when $A\ge k_0$. Taking $A\ge A_0=C_3(f)k_0$ with a sufficiently large integer constant makes this at most $\eta/4$. The type-error sum is at most $C_1(f)\sum_{k\ge A-1}(k+1)^\theta2^{-k}\le\eta/2$. The pool bound from \cref{sec:sum-f} is unchanged. Thus the start layer $A_0$ is $O_f((\log(2/\eta))^{1/(1-\theta)})$.

Apply \cref{lem:threshold-average} as in the full scheme, now with $y_k=4C_2(f)(k+1)^\theta$. For integers $A_1>A_0$, the integral comparison gives
\[
 \sum_{k=A_0}^{A_1}(k+1)^{-\theta}\ge\frac{(A_1+2)^{1-\theta}-(A_0+1)^{1-\theta}}{1-\theta}.
\]
Consequently $A_1=O_f(A_0+\eta^{-1/(1-\theta)})$ suffices. Use $\eta$ proportional to $\varepsilon$. The explicit inverse-scale formula for $f_\beta$ in the proof of \cref{thm:phase} has $\theta=1/\beta-1$, giving the stated specialization.
\end{proof}

\section{Hardness on slow-decaying cost scales}\label{sec:hard-f}
The negative direction uses a numerical matching construction in which a constant fraction of the bins cannot be filled by whole items. We first obtain a small numerical range without reducing the fraction of bad bins.

\subsection{A numerical gap with adjustable range}
\begin{lemma}\label{lem:4partition}
There is a constant $\zeta>0$ for which the following promise problem is NP-hard. The input consists of $4M$ positive integers $v_j$ summing to $MB$, with $c_{\min}B\le v_j\le c_{\max}B$ for absolute constants $0<c_{\min}<c_{\max}<1$, and $B=O(M^3)$. In the YES case the items can be partitioned into $M$ subsets each of sum $B$. In the NO case at most $(1-\zeta)M$ disjoint subsets have sum $B$. Each subset of sum $B$ has four items, one of each of four specified roles.

Moreover, from an instance with parameters $M_0,B_0$ and any integer $J_c\ge1$, we can construct an instance with $M=J_cM_0$ and the same gap, with
\begin{equation}\label{eq:padding}
 B=O\bigl(B_0 J_c 2^{O(\sqrt{\log_2(J_c+2)})}\bigr).
\end{equation}
The construction is polynomial in $M$ and the original input length. All new items are again within absolute constant factors of $B$.
\end{lemma}
\begin{proof}
Use Petrank's bounded-degree three-dimensional matching gap \cite{P94}: it is NP-hard to distinguish a perfect matching on three parts $X,Y,Z$ of size $n$ from maximum matching size at most $(1-\delta)n$ for an absolute $\delta>0$. Petrank's gap for the number of vertices covered exactly once implies this matching gap, since a matching covers exactly three vertices per edge. We may assume equal part sizes and positive degrees; instances without these properties cannot be YES instances. The number $M$ of edges is between $n$ and a constant times $n$.

For each vertex $v$ of degree $d(v)$, make $d(v)$ copies of the vertex item, one marked real and the rest dummy. Make one edge item for each edge. There are $M$ items of each of the four roles (the three parts and the edge). We describe an integer vector encoding and then its numerical representation. Index vertices in each part by $1,\ldots,n$. Assign the first three coordinates $(i,0,0),(0,j,0),(0,0,k)$ to the corresponding vertex items, and assign $(-i,-j,-k)$ to the edge item $(i,j,k)$. Give real vertex items in $X,Y,Z$ the additional flags $1,1,-2$, respectively, and give all other items flag zero. The role digits are $1,5,25,125$ for the four roles, and their required sum is $156$.

Let $D_0=16(n+1)$ and $H_0=100D_0^3$. If an item's coordinate vector is $(c_1,c_2,c_3)$, its flag is $t$, and its role digit is $r$, set
\[
 v=2000H_0+rH_0+16(c_1+D_0c_2+D_0^2c_3)+t,
 \qquad B=8000H_0+156H_0.
\]
All these integers are positive, and all are between $1999H_0$ and $2126H_0$. Thus three items have sum less than $B$, while five have sum greater than $B$. In any exact subset of four, the absolute sum of the coordinate and flag parts is less than $H_0$. Equality to $B$ first forces the sum of the role digits to be $156$. Since the sum of at most four equal powers of five has no carries, the subset contains one of each role. Reduction modulo $16$ now forces the flag sum to be zero, since its absolute value is less than $16$. The remaining coordinate sum vanishes in base $D_0$ with signed digits of absolute value at most $4n<D_0/2$. Successively reducing modulo $D_0$ gives that each coordinate sum is zero. Thus the vertex items have exactly the indices of the edge item. For the real indicators $e_X,e_Y,e_Z\in\{0,1\}$, the flag equation is $e_X+e_Y-2e_Z=0$, which holds precisely when all three indicators agree.

Over all items the role contributions sum to $156MH_0$, the coordinate contributions cancel by incidence counting, and the flags sum to $n+n-2n=0$. Thus the total is $MB$. In the YES case use the real items for matching edges and the dummy copies for all other edges; the degree multiplicities ensure a complete grouping. In the NO case disjoint exact subsets containing real items form a matching, so at least $3\delta n$ real items are not in any such subset. If there are $n_{\mathrm{exact}}$ disjoint exact subsets, only $4(M-n_{\mathrm{exact}})$ items remain outside them. Hence $4(M-n_{\mathrm{exact}})\ge3\delta n$. Since $M=O(n)$, this proves the constant gap. The numerical bound is $B=O(n^3)=O(M^3)$.

For the second assertion, we isolate $J_c$ copies by labels. There are $J_c$ distinct nonnegative integers $\xi_1^{\mathrm{copy}},\ldots,\xi_{J_c}^{\mathrm{copy}}$ in an interval of length $J_c2^{O(\sqrt{\log_2(J_c+2)})}$ such that
\begin{equation}\label{eq:behrend}
 \xi_i^{\mathrm{copy}}+\xi_j^{\mathrm{copy}}+\xi_k^{\mathrm{copy}}=3\xi_l^{\mathrm{copy}}\quad\Longrightarrow\quad i=j=k=l.
\end{equation}
Here is a direct construction using the sphere argument of Behrend \cite{B46}. For large $J_c$ take an integer dimension $d=\max(4,\lceil\sqrt{\log_2 J_c}\rceil)$ and an integer $q_{\mathrm{base}}=\lceil(2dJ_c)^{1/(d-2)}\rceil$. Among the $q_{\mathrm{base}}^d$ vectors in $\{0,\ldots,q_{\mathrm{base}}-1\}^d$, one squared Euclidean norm contains at least $q_{\mathrm{base}}^d/(dq_{\mathrm{base}}^2+1)\ge J_c$ vectors. Encode any $J_c$ such vectors as base-$4q_{\mathrm{base}}$ integers. No carries occur in a sum of three encodings or in three times an encoding. An equality as in \eqref{eq:behrend} makes one vector the average of three vectors on the same sphere. Strict convexity of the squared norm implies that all four vectors agree. The largest encoding is at most $(4q_{\mathrm{base}})^d=J_c2^{O(\sqrt{\log_2 J_c})}$, since $d\log q_{\mathrm{base}}\le\log J_c+O(\sqrt{\log J_c})$. Enumerating all vectors and grouping their norms takes polynomial time in $J_c$. For bounded $J_c$ choose labels by the same construction with larger constant parameters.

Use label $\xi_l^{\mathrm{copy}}$ for the $l$-th copy of the original instance. Let $D_1=8B_0$ and $W_0=100(B_0+D_1(1+\max_l \xi_l^{\mathrm{copy}}))$. Add $W_0+D_1\xi_l^{\mathrm{copy}}$ to each vertex item of copy $l$ and $W_0-3D_1\xi_l^{\mathrm{copy}}$ to each edge item. The new target is $B=4W_0+B_0$. All items lie between $0.97W_0$ and $1.02W_0$, so an exact subset has exactly four items. Its original item sum differs from $B_0$ by an integer multiple of $D_1$. The difference is smaller than $D_1$ in magnitude; hence the original sum is $B_0$. It follows that the four original roles are correct. Their label equation is exactly \eqref{eq:behrend}, so all four items come from the same copy. Conversely, every exact subset within one copy remains exact. Each copy has zero total label offset because its three vertex roles and edge role occur equally often. This proves that the total sum is $J_cM_0B$, the gap is unchanged, and \eqref{eq:padding} holds.
\end{proof}

\begin{corollary}\label{cor:zero-order}
For some absolute constants $\eta_0,\eta_1>0$, both additive $\eta_0$-approximation of minimum order-zero R\'enyi entropy and multiplicative $(1+\eta_1)$-approximation of minimum support size are NP-hard, even for two marginals, one uniform.
\end{corollary}
\begin{proof}
Use the unpadded instance of \cref{lem:4partition} and the two marginals $(v_j/(MB))_{j=1}^{4M}$ and the uniform distribution on $M$ points. In a YES instance the optimum support size is $4M$. For any coupling in a NO instance, write $E$ for its support size minus $4M$. A split source row with $k\ge2$ positive entries touches $k\le2(k-1)$ columns, so at most $2E$ columns touch split rows. Each other column corresponds to an exact subset of the original items, hence $M-2E\le(1-\zeta)M$. Thus the support is at least $(4+\zeta/2)M$, and the entropy gap is at least $\log_2(1+\zeta/8)$. Take $0<\eta_0<\log_2(1+\zeta/8)$ and $0<\eta_1<\zeta/8$. The corresponding YES and NO thresholds are strictly separated for either approximation guarantee.
\end{proof}

\subsection{From numerical gaps to cost gaps}
\begin{lemma}\label{lem:gap-f}
Fix a cost $f$ as in \cref{thm:concave}. Let a numerical gap instance of \cref{lem:4partition} have parameters $M,B$. Suppose a dyadic power $w$ satisfies
\begin{equation}\label{eq:plateau-local}
 Mw\le\tfrac14,\qquad Mf(w)\ge c_1>0,\qquad f(w/B)\ge c_2 f(w),
\end{equation}
for fixed positive constants $c_1,c_2$. If $B\ge 2/(c_{\min}c_2)$, there is a multiplicative gap bounded away from one for minimum $f$-cost coupling of the two distributions
\begin{equation}\label{eq:gap-marginals}
 p=\left(1-Mw,\frac{wv_1}{B},\ldots,\frac{wv_{4M}}B\right),\qquad
 p'=\left(1-Mw,\underbrace{w,\ldots,w}_{M}\right).
\end{equation}
The YES optimum is $C_f(p)$. In the NO case the optimum is at least $(1+\eta_0)C_f(p)$, where $\eta_0>0$ depends only on $c_1,c_2$ and the absolute constants of \cref{lem:4partition}.
\end{lemma}
\begin{proof}
In the YES case an exact grouping of the small source items and a direct placement of the large item give the target marginal. No refinement can decrease $C_f(p)$, by concavity. Thus the stated YES optimum is attained.

For NO, an optimum is attained at a two-marginal transportation vertex. All marginal masses in \eqref{eq:gap-marginals} are integer multiples of $\Delta_*=w/B$, since $w$ is a dyadic power and $1/w$ is an integer. All entries at the vertex are multiples of $\Delta_*$. Let $E=\sum_j(k_j-1)$ be the number of additional nonzero entries from splitting source atoms into $k_j$ pieces. At most $2E$ columns are incident to split atoms. A small column that is not incident to a split atom contains whole small items of total mass $w$; the large source atom cannot fit in it. These columns yield disjoint exact subsets of the integer instance, and their number is at least $M-2E$. Therefore $E\ge\zeta M/2$.

For a source atom of mass $w_0$ that is split into $e+1$ positive pieces in $\Delta_*\Z$, concavity shows its cost is at least $f(w_0-e\Delta_*)+e f(\Delta_*)$. Since $f(w_0-e\Delta_*)\ge(1-e\Delta_*/w_0)f(w_0)$, the cost increment is at least
\begin{equation}\label{eq:f-split}
 e\left(f(\Delta_*)-\frac{\Delta_*}{w_0}f(w_0)\right).
\end{equation}
Every source atom, including the large one, has mass at least $c_{\min}w$, with $c_{\min}$ from \cref{lem:4partition}. The ratio $f(w_0)/w_0$ is nonincreasing. Therefore
\[
 \frac{\Delta_*}{w_0}f(w_0)\le \frac{f(c_{\min}w)}{c_{\min}B}\le \frac{f(w)}{c_{\min}B}.
\]
By \eqref{eq:plateau-local}, the bound $B\ge2/(c_{\min}c_2)$ ensures that the quantity in parentheses in \eqref{eq:f-split} is at least $(c_2/2)f(w)$. Summing over all split rows gives an increase of at least $(\zeta c_2/4)Mf(w)$. On the other hand $C_f(p)\le1+4Mf(w)$, since every small atom is at most $w$ and $f(1)=1$. With $Mf(w)\ge c_1$, the relative gap is at least $\zeta c_2/[4(4+1/c_1)]$.
\end{proof}

We give an accessible-scale condition which makes the preceding lemma a polynomial reduction. The condition uses values at dyadic probabilities.

\begin{theorem}\label{thm:plateau}
Suppose $f$ is polynomial-time evaluable. Assume there are constants $\delta>0$, $c_1,c_2>0$, $C_1,C_2,C_3>0$ such that for every sufficiently large integer $t$ one can compute, in time $2^{C_1t}$, an integer $k\in[t,C_2t]$ and a dyadic power $w\in(0,1]$ satisfying
\begin{equation}\label{eq:plateau-global}
 c_1 2^{-k}\le f(w)\le C_3 2^{-k},\qquad
 f\bigl(w 2^{-\lceil(1+\delta)k\rceil}\bigr)\ge c_2 f(w).
\end{equation}
Then there is a constant $\eta_0>0$ such that a multiplicative $(1+\eta_0)$-approximation for minimum $f$-cost coupling is NP-hard, even for two marginals.
\end{theorem}
\begin{proof}
Start with the unpadded instance from \cref{lem:4partition}, with $M_0$ bins and $B_0=O(M_0^3)$. Take $t=\lceil C_4\log_2(M_0+2)\rceil$, where $C_4$ is sufficiently large in terms of $\delta$. Compute $k,w$ from the hypothesis. Take a constant $c_3>0$ with $c_3C_3\le1/4$ and $c_3\le1/4$, and let $J_c=\lfloor c_3 2^k/M_0\rfloor$. This is positive for large $M_0$, and the padded instance has $M=J_cM_0\in[(c_3/2)2^k,c_3 2^k]$. Because $w\le f(w)$, we have $Mw\le1/4$ and $Mf(w)\ge c_3c_1/2$. From \eqref{eq:padding},
\[
 \log_2 B\le\log_2 B_0+\log_2 J_c+O(\sqrt{\log_2(J_c+2)})\le k+2\log_2 M_0+O(\sqrt{k}+1).
\]
By taking $C_4$ large enough, this is at most $(1+\delta)k$ for large $M_0$. Thus $f(w/B)\ge c_2 f(w)$ by monotonicity and \eqref{eq:plateau-global}. Lemma \ref{lem:gap-f} gives a fixed gap. Since $k=O(\log M_0)$, both the padding and the bit length of the returned dyadic point are polynomial in the original input length. Evaluating $C_f(p)$ to sufficiently small absolute constant error is polynomial time, by the polynomial-time evaluability hypothesis and $C_f(p)\ge1$. Choose an approximation factor strictly between one and the gap factor of \cref{lem:gap-f}; the resulting algorithm would decide the NP-hard promise problem.
\end{proof}

For example, if there are a fixed $h$, a $\delta>0$ and accessible indices $k$ in every interval $[t,Ct]$ with $s_{k+h}-s_k\ge(1+2\delta)k$, one can take $w=2^{-\lceil s_k\rceil}$ whenever those dyadic points are computable within the above time bound. Then $2^{-k-1}\le f(w)\le2^{-k}$ and $f(w2^{-\lceil(1+\delta)k\rceil})\ge2^{-(k+h)}$ for large $k$. Thus \cref{thm:plateau} gives the supercritical negative direction on such accessible windows. The padding estimate \eqref{eq:padding} is what allows the coefficient of $k$ in the required width to approach one.

\subsection{The square-root threshold and the critical parameter}
\begin{proof}[Proof of \cref{thm:phase}]
Let $t=2+\ln(1/x)\ge2$ for $x\in(0,1]$. The function $f_\beta$ has positive derivative, and
\[
 f_\beta''(x)=\frac{\beta t^{\beta-1} f_\beta(x)}{x^2}\left(\beta t^{\beta-1}+\frac{1-\beta}{t}-1\right)<0.
\]
Indeed $\beta t^{\beta-1}\le\beta$ and $(1-\beta)/t\le(1-\beta)/2$. Continuity at zero follows from its definition. The inverse scales are
\[
 s_k=\frac{(2^\beta+k\ln2)^{1/\beta}-2}{\ln2}.
\]
For a fixed $h\ge1$, the difference $s_{k+h}-s_k$ is $O_{\beta,h}((k+1)^{1/\beta-1})$. If $\beta>1/2$, the exponent is less than one. The bounds are effective, by the explicit formula, so \cref{thm:concave} applies with $\Lambda_{f_\beta}=0$.

For $\beta<1/2$, the difference $s_{k+1}-s_k$ grows faster than $k$. For $\beta=1/2$ it is asymptotic to $2(\ln2)k$ and the coefficient for a fixed window of length $h$ is $2h\ln2$. In either case some fixed $h$ and $\delta>0$ give $s_{k+h}-s_k\ge(1+2\delta)k$ for every sufficiently large $k$. The dyadic point at scale $s_k$ can be computed by evaluating the explicit formula to bounded error and rounding up with an additional constant margin. It then has exponent in $[s_k,s_k+3]$, which affects the cost by at most a factor eight by concavity and fits the same window for large $k$. Its bit length is polynomial in $k$. Therefore \cref{thm:plateau} applies. Polynomial-time evaluation of $f_\beta$ follows from rational powers, logarithms and exponentials at the specified precision. This proves both cases.
\end{proof}

\begin{theorem}\label{thm:critical-pair}
There are explicitly defined polynomial-time evaluable concave costs $f_-,f_+$ with $\Lambda_{f_-}=\Lambda_{f_+}=1$ such that minimum $f_-$-cost coupling has a multiplicative EPTAS, whereas for some constant $\eta_+>0$, minimum $f_+$-cost coupling has no polynomial-time $(1+\eta_+)$-approximation under ETH, even for two marginals.
\end{theorem}
\begin{proof}
Define integers $\Delta s_k\ge2$, set $s_0=0$ and $s_{k+1}=s_k+\Delta s_k$, and interpolate linearly between $(2^{-s_k},2^{-k})$, with value zero at zero. This defines a continuous nondecreasing concave function. To check concavity, the slopes on successive intervals, moving toward zero, have ratio
\[
 \frac{2^{\Delta s_k-1}(1-2^{-\Delta s_k})}{1-2^{-\Delta s_{k+1}}}>1
\]
when every $\Delta s_k\ge2$. The inverse scales of the interpolated cost are exactly the given $s_k$.

For $f_-$ let $\Delta s_k=2$ except when $k$ is a sufficiently large power of two, when we set $\Delta s_k=k-\lceil(\log_2 k)^2\rceil$. For $f_+$ use $\Delta s_k=k+\lceil k^{3/4}\rceil$ at those powers of two, and $2$ otherwise. For each fixed window length $h$, eventually a window of length $h$ contains at most one exceptional index. This proves $\Lambda_{f_-}=\Lambda_{f_+}=1$, since the length-one windows at exceptional indices attain the limiting value. Moreover, for $f_-$ and any fixed $\gamma>4$, the width of a window beginning at $k$ is at most $k-\gamma\log_2(k+2)+C_h$. In a window containing an exceptional index $j$ we have $j\le k+h$, so the total width is at most $k+3h-\lceil(\log_2 k)^2\rceil$ for large $k$; in other windows the width is $2h$. These bounds are effective and \cref{thm:concave} gives an EPTAS.

For $f_+$ we use a quasipolynomial reduction. Start with the unpadded numerical instance of size $M_0$ and take the smallest power of two $k$ above $C(\log_2(M_0+2))^{4/3}$ for a sufficiently large constant $C$. Set $w=2^{-s_k}$, so $f_+(w)=2^{-k}$. Pad with $J_c=\lfloor 2^{k-2}/M_0\rfloor$ copies. Then $M=J_cM_0\in[2^{k-3},2^{k-2}]$ for large $M_0$. Since $w\le f_+(w)$, the first two conditions of \eqref{eq:plateau-local} hold. As before,
\[
 \log_2 B\le k+2\log_2 M_0+O(\sqrt{k}+1)\le k+\lceil k^{3/4}\rceil=\Delta s_k
\]
by the choice of $C$. Consequently $w/B\ge2^{-s_{k+1}}$ and $f_+(w/B)\ge f_+(w)/2$. Lemma \ref{lem:gap-f} gives a constant gap. The new input length and reduction time are at most $2^{O((\log M_0)^{4/3})}$. Since the original numerical gap is NP-hard by a polynomial reduction from SAT, a polynomial-time fixed-gap solver would give a $2^{\operatorname{polylog}(n)}$-time algorithm for SAT on sparse instances of $n$ variables, contrary to ETH. This proves the negative assertion.

For either function, $\Delta s_k\ge2$ and $\Delta s_k=O(k+1)$. Given a positive rational input $x$, we can locate its interpolation interval by scanning indices until $2^{-s_{k+1}}\le x$. The number of indices is at most $O(1+\log(1/x))$ and the dyadic exponents have polynomial bit length in the input. Linear interpolation gives an exact rational value in polynomial time. This also establishes the claimed evaluability.
\end{proof}

\section{Conclusion}
Minimum-entropy coupling admits efficient approximation schemes at every finite positive rational order, with an arbitrary number of marginals. The algorithmic and hardness results leave a gap of one in the precision exponent. Can this gap be closed, in particular by a near-linear precision exponent for Shannon entropy? Does restricting the number of marginals change the optimal exponent? For general concave costs, the local inverse-scale conditions yield a sharp transition for the family in \cref{thm:phase}. A characterization of the irregular critical scales with $\Lambda_f=1$ remains open. The uniformity construction also raises the question of which effective properties of a fixed cost suffice for a uniform approximation scheme.

\section*{AI Disclosure}
The author selected the research problems, set the main objectives, and guided the research strategy, redirecting the investigation when difficulties became apparent. OpenAI's GPT-6 and GPT-6.2 assisted with mathematical exploration, proof development and review, and manuscript preparation. Anthropic's Claude Opus 5.5 provided additional feedback on proofs and presentation. The author takes responsibility for the final content.

\appendix
\section{Uniformity and intermediate approximation complexity}\label{sec:intermediate}
We give two constructions based on delayed diagonalization \cite{Lad75}. The first establishes a separation between fixed-accuracy tractability and effective uniform approximation under $\Lambda_f=0$. The second gives intermediate complexity for fixed-accuracy gap problems. Both use the same finite-instance stability property.

\subsection{Stability on a finite instance}
Let a rational marginal instance have $N$ positive marginal entries and let $D$ be the product of their denominators. The transportation matrix has zero-one entries and rank at most $N$. At any vertex, its positive coordinates are the unique solution on a linearly independent set of columns. Select a nonsingular square submatrix $A_*$ of order $r_*\le N$. Cramer's rule and Hadamard's inequality give, for every positive vertex coordinate $q_z$,
\begin{equation}\label{eq:vertex-min}
 q_z\ge\frac1{D|\det A_*|}\ge\frac1{DN^{N/2}}.
\end{equation}
The numerator in Cramer's rule is an integer divided by $D$, and the determinant of a zero-one matrix is bounded in absolute value by $r_*^{r_*/2}$. Thus if two concave costs agree at zero and on $[2^{-T_*},1]$, with $T_*\ge\log_2 D+(N/2)\log_2 N$, their optimum values for this instance coincide. Both optima occur at vertices and all vertex coordinates lie in the range of agreement. For an explicit binary encoding of length $l$, the sufficient choice $T_*=(l+2)^3$ is computable from the encoding alone. For two marginals, total unimodularity gives the stronger bound $q_z\ge 1/D\ge2^{-l}$, so $T_*=l$ suffices.

\subsection{Fixed-accuracy approximation without an effective PTAS}
\begin{proof}[Proof of \cref{thm:uniformity}]
We construct an increasing sequence of integers $0=s_0<s_1<\cdots$ with increments at least two. Let $\phi$ be the piecewise linear function obtained by interpolating the points $(2^{-s_k},2^{-k})$ for $k\ge0$, and put $\phi(0)=0$. Define
\begin{equation}\label{eq:uniform-f}
 f(x)=\frac{\phi(x)+2x-x^2}{2}.
\end{equation}
For any such sequence, write $x_k=2^{-s_k}$. The slope of $\phi$ on $[x_{k+1},x_k]$ is $d_k=2^{-k-1}/(x_k-x_{k+1})$. Since $x_{k+1}\le x_k/4$, we have
\[
 \frac{d_{k+1}}{d_k}=\frac{x_k-x_{k+1}}{2(x_{k+1}-x_{k+2})}\ge\frac{x_k-x_{k+1}}{2x_{k+1}}\ge\frac32.
\]
Thus $\phi$ is continuous, increasing and concave, with $\phi(0)=0$ and $\phi(1)=1$. Continuity at zero follows from $\phi(x_k)=2^{-k}$ and $x_k\to0$. The quadratic term in \eqref{eq:uniform-f} makes $f$ strictly increasing and strictly concave. Concavity gives $\phi(x)\ge x$, and consequently
\begin{equation}\label{eq:uniform-compare}
 \tfrac12 \phi(x)\le f(x)\le\tfrac32 \phi(x)\qquad(0\le x\le1).
\end{equation}
We will choose the increments so that $s_{k+1}-s_k=o(k)$, while the cost has no effective PTAS.

\paragraph{A hard extension at a prescribed accuracy.} Suppose that $s_0,\ldots,s_{k_0}$ have already been fixed. For an integer $\nu\ge1$, temporarily extend the sequence by
\begin{equation}\label{eq:uniform-extension}
 s_{k+1}-s_k=2+\left\lceil\frac{k}{\nu}\right\rceil\qquad(k\ge k_0).
\end{equation}
Use $\phi_\nu$ and $f_\nu$ to denote the costs for this temporary extension, with $f_\nu$ given by \eqref{eq:uniform-f}. For every $k\ge k_0$ the extension satisfies
\[
 s_{k+4\nu}-s_k=\sum_{r=0}^{4\nu-1}\left(2+\left\lceil\frac{k+r}{\nu}\right\rceil\right)\ge4k.
\]
Take an unpadded numerical gap instance from \cref{lem:4partition}. For its parameters $M,B$ the construction has $B=\Theta(M^3)$. Set $k=\lceil\log_2(4M)\rceil$ and $w=2^{-s_k}$. For all sufficiently large $M$, we have $k\ge k_0$ and $\log_2 B\le4k$. It follows that
\begin{align*}
 Mw&\le M2^{-k}\le\tfrac14,\\
 Mf_\nu(w)&\ge\tfrac12 M2^{-k}\ge\tfrac1{16},\\
 w/B&\ge 2^{-s_{k+4\nu}}.
\end{align*}
Combining the last inequality with \eqref{eq:uniform-compare} gives
\begin{equation}\label{eq:uniform-plateau}
 f_\nu(w/B)\ge\tfrac12 2^{-(k+4\nu)}\ge\tfrac13\,2^{-4\nu}f_\nu(w).
\end{equation}
The construction of \cref{lem:gap-f} now applies to the two marginals in \eqref{eq:gap-marginals}, with $c_1=1/16$ and $c_2=2^{-4\nu}/3$. More precisely, its proof gives the following bound in the NO case, for sufficiently large $M$:
\begin{align*}
 \frac{\OPT_{f_\nu}-C_{f_\nu}(p)}{C_{f_\nu}(p)}&\ge\frac{\zeta c_2 Mf_\nu(w)}{4(1+4Mf_\nu(w))}\\
 &\ge\frac{\zeta}{240}\,2^{-4\nu}.
\end{align*}
The YES optimum equals $C_{f_\nu}(p)$. Choose an absolute integer $d_0\ge1$ with $2^{-d_0}<\zeta/240$ and set
\begin{equation}\label{eq:uniform-accuracy}
 j_\nu=4\nu+d_0,\qquad \eta_\nu=2^{-j_\nu}.
\end{equation}
For any fixed prefix and $\nu$, the exponents of the temporary extension satisfy $s_k=O((k+1)^2)$, with a constant depending on the prefix. One can generate them and evaluate $f_\nu$ exactly at rational inputs in polynomial time. In the reduction, $k=O(\log M)$, so the probability $w$ and the rational threshold $C_{f_\nu}(p)$ have polynomial bit length. The finitely many smaller source instances can be decided directly. Hence the two-marginal restriction of $\operatorname{Gap}_{f_\nu}(\eta_\nu)$ is NP-hard, with a gap parameter depending on $\nu$ but independent of the fixed prefix.

\paragraph{Clocked candidates.} Enumerate pairs $(A_\nu,P_\nu)$ of deterministic Turing machines. The first machine takes a rational marginal instance, a threshold and an accuracy index $j$. The second takes $j$ and attempts to output two integers $u\ge1$ and $d\ge0$. For a pair whose second machine terminates at $j_\nu$ with valid output $(u_\nu,d_\nu)$, define its clocked decision machine at that index by running $A_\nu$ for at most
\begin{equation}\label{eq:uniform-clock}
 u_\nu(l+1)^{d_\nu}
\end{equation}
steps on a threshold instance of length $l$. If the machine does not return a decision within this clock, it is deemed to fail. At each fixed $\nu$ this is a polynomial clock.

To process such a pair, take the currently fixed sequence prefix and use the temporary extension \eqref{eq:uniform-extension}. Its two-marginal gap problem at $\eta_\nu$ is NP-hard. Because $\mathrm P\ne\mathrm{NP}$, the clocked decision machine must fail on some promised instance. Such an instance can be found by exhaustive search: enumerate rational two-marginal instances and positive rational thresholds, compute their optima for $f_\nu$ by enumerating transportation vertices, and simulate the clocked machine. Exact rational evaluation of $f_\nu$ makes the promise and the correctness of a decision decidable. Denote a resulting witness by $I_\nu$ and its bit length by $l_\nu$.

Extend the current prefix by \eqref{eq:uniform-extension} until the search has found a witness and the last exponent is at least $l_\nu$. All costs of positive transportation vertex coordinates for $I_\nu$ are then fixed, by the two-marginal stability bound above. In particular, every subsequent extension of this prefix satisfies
\begin{equation}\label{eq:uniform-frozen}
 \OPT_f(I_\nu)=\OPT_{f_\nu}(I_\nu).
\end{equation}
This preserves the promise and the failure of the clocked machine.

\paragraph{Scheduling the construction.} We specify a discrete clock indexed by the cost layer $k$. Initially $s_0=0$ and no pair is active. Index finite binary strings by length and then lexicographically. A valid string encodes a pair of machines, and its index is the index $\nu$ of that pair. At tick $k$, inspect string $k+1$ and register its pair if the encoding is valid. Simulate one further step of every registered unfinished computation $P_\nu(j_\nu)$. Whenever such a computation halts with valid output, append the pair to a queue. Order simultaneous arrivals by their indices. Each pair is appended at most once.

If no pair is active and the queue is nonempty, start processing its first pair. The witness search refers to the entire temporary extension of the prefix at this starting tick. At each tick, advance this search by one Turing step unless it has already terminated. Append the next increment $s_{k+1}-s_k$ using \eqref{eq:uniform-extension} for the active pair. If no pair is active, append an increment of two. Finish the active stage after appending the increment if a witness has been found and $s_{k+1}\ge l_\nu$. Thus at least one interval is fixed in each stage. No future stage changes any interval already fixed.

Every active stage terminates. Its witness search halts by NP-hardness and $\mathrm P\ne\mathrm{NP}$, and the exponents increase by at least two at each tick. Every pair for which $P_\nu(j_\nu)$ returns valid output is eventually processed: the interleaved simulations detect its termination, and only finitely many pairs precede it in the queue when it is appended. Each preceding stage terminates.

For every $k\ge0$, the increment satisfies $2\le s_{k+1}-s_k\le k+3$, so
\begin{equation}\label{eq:uniform-exponent}
 2k\le s_k\le O((k+1)^2).
\end{equation}
In fact $s_{k+1}-s_k=o(k)$. Fix any $\delta>0$ and take an integer $\nu_0$ with $1/(\nu_0+1)<\delta/2$. Each pair with index at most $\nu_0$ is active at most once, and all of its active ticks form a finite interval. Their union is finite. After these intervals, an active pair has index $\nu>\nu_0$, or there is no active pair. In both cases
\[
 \frac{s_{k+1}-s_k}{k}\le\frac{3}{k}+\frac{1}{\nu_0+1}<\delta
\]
for sufficiently large $k$. The inverse cost scales of $\phi$ are precisely $s_k$. In particular, for each fixed $h\ge1$,
\[
 s_{k+h}-s_k=\sum_{r=0}^{h-1}(s_{k+r+1}-s_{k+r})=o(k).
\]
Let $s_k^f$ denote the inverse cost scales of the function $f$ in \eqref{eq:uniform-f}. By \eqref{eq:uniform-compare}, $s_{k-1}\le s_k^f\le s_{k+1}$ for $k\ge1$. Consequently
\[
 0\le s_{k+h}^f-s_k^f\le s_{k+h+1}-s_{k-1}=o(k)
\]
for each fixed $h$. This proves $\Lambda_f=0$.

\paragraph{Exact polynomial-time evaluation.} All computations of clock bounds and all exhaustive searches are carried out through the one-step simulations in the construction. At tick $k$ there are at most $k+1$ registered machines. An encoding from the first $k+1$ binary strings can be generated in polynomial time in $k+1$, including the validation of the encoding. Each bound computation has run for at most $k+1$ simulated steps, so its configuration and any output have polynomial bit length in $k+1$. The input to a new witness search consists of a finite prefix, the pair of machines, and the returned integers. These data have polynomial length in $k+1$ by \eqref{eq:uniform-exponent}. Its configuration also has polynomial length, since only one simulated step is executed per tick. The computation of the clock in \eqref{eq:uniform-clock} is included in the step-by-step simulation of the witness search. The queue operations, the addition of a scale increment, and the comparison of $s_{k+1}$ with a returned witness length use polynomial-time arithmetic. Simulating the construction through tick $k$ therefore takes time polynomial in $k+1$.

For a positive rational input $x$ of bit length $l$, we have $x\ge2^{-l}$. By \eqref{eq:uniform-exponent}, generating at most $l+1$ layers suffices to find an interval $[2^{-s_{k+1}},2^{-s_k}]$ containing $x$. The interpolation formula is
\[
 \phi(x)=2^{-k-1}+\frac{x-2^{-s_{k+1}}}{2^{-s_k}-2^{-s_{k+1}}}\,2^{-k-1}.
\]
All operands have polynomial bit length in $l$. This formula and \eqref{eq:uniform-f} give $f(x)$ as an exact rational number in polynomial time. At $x=0$ return zero. The final cost has the claimed regularity and evaluation complexity.

\paragraph{Nonexistence of an effective PTAS.} Suppose that an effective PTAS exists for this cost, even just for two marginals. It would give a uniform algorithm for $\operatorname{Gap}_f(2^{-j})$: run the approximation algorithm at accuracy $2^{-j-1}$, then compare the cost of the returned feasible coupling with $(1+2^{-j-1})T$. In a YES instance the cost is at most this threshold, and in a NO instance it is at least $(1+2^{-j})T$. The exact evaluation of $f$ and the explicit output representation make this comparison polynomial in the output bit length. Hence the resulting gap algorithm has a computable time bound of the form $F(j)(l+1)^{d_{\mathrm{time}}(j)}$. It occurs in the enumeration as a pair $(A_\nu,P_\nu)$, with $P_\nu$ returning such a bound at $j_\nu$. By the scheduling property this pair is processed. Its witness $I_\nu$ has unchanged optimum by \eqref{eq:uniform-frozen}, so the claimed gap algorithm fails on a promised instance within its own time bound. This is a contradiction. Finally, $\Lambda_f=0$ and polynomial-time evaluability imply the fixed-accuracy algorithms by \cref{thm:concave}. This proves \cref{thm:uniformity}.
\end{proof}

\subsection{Intermediate complexity at a fixed accuracy}
We prove \cref{thm:ladner} by alternating two extensions of a concave cost from a fixed interval to the origin. One has an EPTAS and the other has a fixed NP-hard gap. The stability property from the preceding construction lets us preserve witnesses against both decision algorithms and reductions.

\subsubsection{Two extensions of a fixed prefix}
Suppose the cost has been fixed on $[x_0,1]$, where $x_0$ is a positive dyadic power. It is strictly increasing and strictly concave on this interval. Write $d_{\mathrm{lin}}=f'_+(x_0)$ and $c_{\mathrm{int}}=f(x_0)-d_{\mathrm{lin}}x_0>0$. At the initial point $x_0=1$ take $d_{\mathrm{lin}}=0$ and $c_{\mathrm{int}}=1$. For a function $\varphi:[0,1]\to[0,1]$ with $\varphi(0)=0$ and $\varphi(1)=1$, extend the cost by
\begin{equation}\label{eq:extension}
 f(x)=d_{\mathrm{lin}}x+c_{\mathrm{int}} \varphi(x/x_0),\qquad 0\le x\le x_0.
\end{equation}
If $\varphi$ is increasing and strictly concave, the extension is increasing and strictly concave. Its left derivative at $x_0$ is $d_{\mathrm{lin}}+(c_{\mathrm{int}}/x_0)\varphi'_-(1)\ge d_{\mathrm{lin}}$. Thus the join preserves concavity. We use the following two choices of $\varphi$.

\paragraph{An easy extension.} Set $\varphi(u)=2u-u^2$. Then on $[0,x_0]$ the cost is $c_{\mathrm{lin}}x-c_{\mathrm{quad}}x^2$, with $c_{\mathrm{lin}}=d_{\mathrm{lin}}+2c_{\mathrm{int}}/x_0$ and $c_{\mathrm{quad}}=c_{\mathrm{int}}/x_0^2>0$. This extension has an EPTAS. To see this, define $\psi(x)=c_{\mathrm{lin}}x-f(x)$. Concavity gives $0\le f(y)-f(x)\le c_{\mathrm{lin}}(y-x)$ for $0\le x\le y\le1$. Therefore $\psi$ is nonnegative and nondecreasing, and $\psi(y)-\psi(x)\le c_{\mathrm{lin}}(y-x)$. Minimizing the complete source cost is equivalent to maximizing $\sum_w \psi(w)$, since the total mass is one.

Take a dyadic threshold $\tau\le x_0$ such that $c_{\mathrm{quad}}\tau\le\varepsilon/4$. Choose a dyadic grid width $\tau'$ at most both $\tau/2$ and $\varepsilon\tau/(4c_{\mathrm{lin}})$. For an optimal source $q$, discard the weights at most $\tau$. The loss of profit is at most
\[
 \sum_{w\le\tau}\psi(w)=c_{\mathrm{quad}}\sum_{w\le\tau}w^2\le c_{\mathrm{quad}}\tau.
\]
Round each remaining weight down to a multiple of $\tau'$. Their number is at most $1/\tau$, so their total profit loss is at most $c_{\mathrm{lin}}\tau'/\tau$. This partial source still admits a packing in every marginal. Enumerate the counts of all positive multiples of $\tau'$ up to one, with total count at most $1/\tau$, and test their feasibility separately for each marginal by the count-vector dynamic program of \cref{sec:head}. Choose a feasible partial source of maximum profit. Greedy completion adds nonnegative profit, and merging repeated outcomes cannot increase the concave cost. The resulting cost is at most $\OPT_f+\varepsilon/2\le(1+\varepsilon)\OPT_f$. For a fixed extension the enumeration depends only on $\varepsilon$, while feasibility testing and completion take polynomial time in the input. Thus, for each fixed rational $\eta>0$, the promise problem $\operatorname{Gap}_f(\eta)$ for this extension belongs to $\mathrm P$.

\paragraph{A hard extension.} Put $x_j^{\mathrm{hard}}=2^{-10j(j+1)}$ for integers $j\ge0$. Let $\varphi_0$ interpolate linearly between the points $(x_j^{\mathrm{hard}},2^{-j})$, with $\varphi_0(0)=0$, and set $\varphi(u)=(\varphi_0(u)+2u-u^2)/2$. The slopes of $\varphi_0$ increase toward zero, because the consecutive exponents differ by $20(j+1)\ge2$ and the same slope calculation as in \cref{thm:critical-pair} applies. The quadratic term makes $\varphi$ strictly concave, and both terms are strictly increasing. It is continuous at zero.

For a numerical instance from \cref{lem:4partition} before padding, with $M$ bins and $B_0=O(M^3)$, take $j=\lfloor(\log_2 M)/2\rfloor$ and $w=x_0x_j^{\mathrm{hard}}$. For all sufficiently large $M$,
\begin{align*}
 Mw&\le Mx_0 2^{-10j(j+1)}\le1/4,\\
 (c_{\mathrm{int}}/2)2^{-j}&\le f(w)=d_{\mathrm{lin}}x_0x_j^{\mathrm{hard}}+\frac{c_{\mathrm{int}}}2(2^{-j}+2x_j^{\mathrm{hard}}-(x_j^{\mathrm{hard}})^2)\le c_{\mathrm{int}}2^{-j},\\
 Mf(w)&\ge (c_{\mathrm{int}}/2)\sqrt M\ge1.
\end{align*}
Also $\log_2 B_0\le 3\log_2 M+O(1)<20(j+1)$ for sufficiently large $M$. Hence $w/B_0\ge x_0x_{j+1}^{\mathrm{hard}}$ and
\[
 f(w/B_0)\ge (c_{\mathrm{int}}/2)2^{-(j+1)}\ge f(w)/4.
\]
Lemma \ref{lem:gap-f}, with $c_1=1$ and $c_2=1/4$, gives a multiplicative gap bounded below by an absolute constant. In particular there is one rational $\eta_*>0$ such that for every fixed prefix the hard extension has an NP-hard promise problem $\operatorname{Gap}_f(\eta_*)$. The instance threshold is the cost of its first marginal, which is rational for the extensions used below. The scale $w$ has polynomial bit length. The required lower bound on the instance size may depend on the fixed prefix; the finite set of smaller instances can be decided directly in the reduction.

\subsubsection{The construction and its evaluation algorithm}
Enumerate the deterministic polynomial-clocked decision machines, and enumerate pairs consisting of a deterministic polynomial-clocked map and a positive rational number $\eta$. A clocked machine is interrupted after its specified polynomial number of steps. These enumerations include every deterministic polynomial-time algorithm and every deterministic polynomial-time reduction. They can be obtained by listing binary encodings of machines, unary clock exponents and rational parameters in order of length.

Start at $x_0=1$ with value one. At odd stages use the hard extension in \eqref{eq:extension}. At the $r$-th such stage search for a promised instance of $\operatorname{Gap}_f(\eta_*)$ on which the $r$-th decision machine errs. The search refers to the entire temporary cost, obtained by extending the current fixed prefix to zero using the hard template. For each rational marginal instance and rational threshold, compute the exact optimum by enumerating the vertices of the transportation polytope. This is a finite computation: enumerate independent sets of joint-outcome columns, solve the corresponding rational linear systems, and test feasibility. The temporary cost is exactly rational at rational points. Since its gap problem is NP-hard and $\mathrm P\ne\mathrm{NP}$, a promised counterexample to the clocked decision machine exists.

At even stages use the easy extension. For the $r$-th enumerated pair of a map and a rational gap $\eta$, search for a Boolean formula on which the map fails as a reduction from SAT to $\operatorname{Gap}_f(\eta)$. For each formula we can decide satisfiability by enumeration, run the clocked map, check its output format, and compute the exact optimum of its marginal instance. A satisfiable formula must map to an instance of value at most the threshold, and an unsatisfiable formula to one of value at least $(1+\eta)$ times the threshold. Thus a failure includes an invalid encoding or an output not in the required promise set. Such a failure must exist, because the gap problem of the temporary easy extension belongs to $\mathrm P$.

After obtaining a witness at either stage, continue the temporary extension to a dyadic endpoint $2^{-T_*}<x_0$. Choose $T_*$ large enough that \eqref{eq:vertex-min} applies to the witness instance and $f(2^{-T_*})\le f(x_0)/2$. If the output of the map is invalid, only the latter requirement is needed. Fix the cost on the resulting interval and start the next stage. By \eqref{eq:vertex-min}, all future extensions preserve the optimum of every witness instance. Each stage terminates, the endpoints tend to zero, and the bound by half the previous endpoint value gives continuity at zero. Every finite prefix is increasing and concave. Strict concavity on each extension interval and the derivative inequality at joins imply strict concavity on $(0,1]$, and also on $[0,1]$ by continuity and strict concavity on every interior interval. The same construction gives strict increase. The final cost is normalized by $f(0)=0$ and $f(1)=1$.

We specify the endpoint selection by a clock to obtain polynomial-time evaluation. At each integer dyadic exponent $t$, simulate one further Turing step of the witness search of the current stage, unless the search has already terminated. Advance the exponent by one at every tick. End the stage at the first exponent strictly greater than its starting exponent at which a witness has been found, the stability bound $t\ge(l+2)^3$ holds when needed, and the value has decreased by at least half. The exhaustive search within a stage always uses the fixed prefix and the single temporary extension chosen at its start. It does not depend on future stage boundaries. The initialization of this search and its machine simulation can use a standard multitape Turing machine. A stage's input consists of its finite prefix, its candidate machine and its fixed gap parameter.

All bookkeeping at the first $t$ ticks is polynomial in $t$. In detail, at a cut from $x_0$ to $x_1=2^{-t}$ set $u=x_1/x_0$. The new right derivative and intercept used in \eqref{eq:extension} are
\begin{equation}\label{eq:update-db}
 d_{\mathrm{lin}}'=d_{\mathrm{lin}}+\frac{c_{\mathrm{int}}}{x_0}\varphi'_+(u),\qquad c_{\mathrm{int}}'=c_{\mathrm{int}}\bigl(\varphi(u)-u \varphi'_+(u)\bigr).
\end{equation}
At a breakpoint of $\varphi_0$ the right derivative is taken from the interval with larger arguments. Strict concavity and $\varphi(0)=0$ imply $c_{\mathrm{int}}'>0$. All values and derivatives in \eqref{eq:update-db} are rational. For either template, at a dyadic argument of exponent at most $t$, their numerators and denominators have $O(t+1)$ bits. For the hard template this follows from locating $j$ with $x_{j+1}^{\mathrm{hard}}\le u\le x_j^{\mathrm{hard}}$; the exponents of both endpoints are $O(t+1)$, and linear interpolation and differentiation use a constant number of rational operations. Maintaining a common denominator for $d_{\mathrm{lin}},c_{\mathrm{int}}$, the update multiplies this denominator by an integer of bit length $O(t+1)$. Since there are at most $t$ cuts, the accumulated denominator has $O((t+1)^2)$ bits. Moreover $0\le d_{\mathrm{lin}}'\le1/x_1$ and $0<c_{\mathrm{int}}'\le1$, so the numerators have polynomial bit length as well. Every stage description and the list of preceding intervals consequently have polynomial length in $t$. There are at most $t$ candidate machines to initialize, their encodings can be generated in polynomial time in $t$, and a simulation of one more search step takes polynomial time in the length of its current configuration. After $t$ ticks every such configuration has length polynomial in $t$. The stability and halving tests take polynomial time by the rational bit bounds. This proves the stated bookkeeping bound.

Given a positive rational input $x$ of bit length $l$, simulate the construction through exponent $\lceil\log_2(1/x)\rceil+1\le l+1$. Its prefix and current temporary extension determine the value at $x$, because subsequent cuts only change values at smaller arguments. Evaluate the relevant template using \eqref{eq:extension}; in the hard template, locate the adjacent dyadic breakpoints and interpolate exactly. The rational evaluation uses polynomial time in $l$ by the preceding bit bounds. At zero return zero. This establishes polynomial-time exact evaluation of the final cost.

For each polynomial-clocked decision machine, its odd-stage witness remains a promised counterexample for the final cost. Hence $\operatorname{Gap}_f(\eta_*)\notin\mathrm P$. A PTAS for the cost would solve that gap, by choosing a fixed accuracy smaller than $\eta_*$ and comparing the exact cost of the returned feasible coupling with $(1+\eta_*)T$. For each clocked map and rational $\eta>0$, its even-stage witness remains a failure of the corresponding SAT reduction. Thus none of these gap problems is NP-hard under the specified reductions. This proves \cref{thm:ladner}.

\end{document}